\documentclass[a4paper, 11pt]{article}

\usepackage{jheppub}
\makeatletter
\gdef\@fpheader{}
\makeatother

\usepackage{amsmath}
\usepackage{amssymb}
\usepackage{bm}
\usepackage{mathtools}
\usepackage{float}

\usepackage{graphicx}
\usepackage{booktabs}
\usepackage{placeins}

\title{\boldmath
Disruption-induced sideways forces in tokamaks with multiple resistive walls
}

\author[a]{Denis V. Mironov}

\affiliation[a]{
    Independent Researcher, Mountain Brook, AL, USA
}

\abstract{
The paper is devoted to the analytical calculation of the net lateral (sideways) force acting on conducting structures along a fixed horizontal direction in tokamaks. The approach extends the single-wall model [\href{https://doi.org/10.1063/1.4990009}{D. V. Mironov and V. D. Pustovitov, \textit{Phys. Plasmas} \textbf{24}, 092508 (2017)}] to an arbitrary number $N$ of concentric resistive walls. The magnetic perturbation $\mathbf{b}$ is assumed to evolve as $\mathrm{exp}(\gamma t)$, where $\gamma$ is the growth rate of a non-rotating kink mode and $t$ is time. The mode structure of $\mathbf{b}$ is constrained by the requirement that the sideways force on the plasma is negligible compared with that on the innermost wall. This condition couples the $(m,n)=(1,1)$ and $(m,n)=(1,-1)$ harmonics of $\mathbf{b}$. The spatial structure of $\mathbf{b}$ is determined separately in each vacuum region, with the solutions matched through thin-wall boundary conditions. For a given perturbation amplitude at the plasma surface, $\mathbf{b}$ at the $i$-th wall depends on the electromagnetic responses of all $N$ walls. This formulation allows the sideways force acting on the $i$-th wall to be calculated as a function of $\{\gamma \tau_{j}\}_{j=1}^{N}$, where $\tau_{j}$ is the resistive wall time of the $j$-th wall. The $N=1$ limit recovers the original single-wall result cited above. In the coincident-wall limit, the net force reduces to the same result with an effective wall time $\tau_{\mathrm{eff}}\equiv\sum_{j=1}^{N}\tau_j$. For $N=2$, the predicted force on the first wall agrees with that of the double-wall model [\href{https://doi.org/10.1134/S1063780X2660101X}{D. Abate et al., \textit{Plasma Phys. Rep.} \textbf{52}, 1109–1120 (2026)}], while the prediction for the second wall differs. At fixed $\gamma>0$ and a given perturbation amplitude at the plasma surface, adding an outer wall reduces the magnitude of the force on the innermost wall. This effect is illustrated for $N=1,2,3$ using the wall parameters of the RFX-mod device [\href{https://doi.org/10.1088/1741-4326/ada36f}{D. Abate et al., \textit{Nucl. Fusion} \textbf{65}, 026028 (2025)}]. For $N\ge2$, a critical radius is identified beyond which the force on a wall opposes that on the innermost wall. The individual wall forces may therefore partially or even completely cancel one another. Within the quasi-cylindrical approximation, the normalized force-balance residual can be of order unity even for arbitrarily small perturbations. Whether the predicted force reversal and cancellation persist when toroidal corrections are included remains an open question.
}

\begin{document}

\raggedbottom

\maketitle




\section{Introduction}
\label{sec:introduction}

Disruption-induced electromagnetic loads in tokamaks can threaten the integrity of the vacuum vessel and surrounding conducting structures. A major concern is the net lateral (sideways) force acting along a fixed horizontal direction. Its importance became evident after significant horizontal displacements of the JET vessel were reported in the mid-1990s~\cite{Litunovski1995ToroidalAsymmetry, Bertolini1995, Andrew1995, JET1995Progress, Noll1996, Buzio1996, Riccardo2000Modelling, Riccardo2000Parametric, Riccardo2000Forces}, with forces inferred to reach approximately 4 MN~\cite{Riccardo2000Forces, Riccardo2010JET, Hender2010JET, Romanelli2011ITER, Romanelli2011JET, Gerasimov2014}. Since then, a substantial effort has been devoted to developing analytical~\cite{Riccardo2000Forces, Zakharov2008, Strauss2010, Zakharov2012, Strauss2013, Strauss2015AsymmetricWallForce, Mironov2015, Pustovitov2015, Mironov2017, Martynov2020, Comment-Pustovitov2020, Martynov2020Response, Mironov2026-on-magnetic-fields,  MartynovDrozdov2020, Pustovitov2021Rotating, Pustovitov2022Scalings, Yankoskiy-2022, Pustovitov2026CouplingSurface, Abate2026DoubleWall} and numerical~\cite{Strauss2010, Strauss2013, Strauss2014ToroidalRotation, Strauss2015AsymmetricWallForce, Albanese2015, Roccella2016, Strauss2017JETAVDE, Strauss2018FastCurrentQuench, Testoni2018DampingEffect, Sovinec2019, Martynov2020, MartynovDrozdov2020, Strauss2020, Artola2021VDE, Artola2022, Sadakov2022, Sadakov2024, Jiang2024RotatingSidewaysForces} approaches to predicting such loads under different disruption scenarios. 

Despite this progress, reliably predicting the magnitude and scaling of sideways wall forces remains challenging. This uncertainty becomes particularly important when extrapolating experimental observations and theoretical predictions to larger devices such as ITER. For a scenario including vertical displacement events (VDEs) and halo currents, a peak sideways wall force of about 70 MN was predicted~\cite{Strauss2010}, while simulations of specific strongly mitigated ITER disruptions yield forces below 1 MN~\cite{Artola2022}. Models developed for the disruption phase prior to the onset of halo currents also produce a wide range of estimates: 40--80 MN for single-harmonic approaches under specified assumptions~\cite{Mironov2015}, while the non-rotating coupled-kink model yields about 3.2~MN~\cite{Mironov2017}. For a different set of parameters, it was obtained~\cite{Pustovitov2021Rotating} 8.5~MN for a locked mode and adopted 17~MN as a conservative estimate accounting for the possible enhancement due to mode rotation. Because these estimates correspond to different physical assumptions and disruption scenarios, they should not be interpreted as predictions for identical conditions. Nevertheless, the significant spread in existing estimates makes identifying the relevant physics essential for assessing wall forces and safety margins.

One particularly important aspect in this context is the proper treatment of the force on the plasma. In their single-wall model~\cite{Mironov2017}, the authors explicitly incorporated the condition of a vanishing sideways force acting on the plasma along a fixed horizontal direction
\begin{equation}
\label{eq:F_X_pl=0-intro}
    F_X^{\mathrm{pl}} = 0.
\end{equation}
Strictly speaking, this should be understood in the sense that the force on the plasma is considered negligible compared with that on the wall, rather than precisely zero (see details in~\cite{Pustovitov2015}). Condition~\eqref{eq:F_X_pl=0-intro} is a crucial element of the model. Its imposition establishes a relation between different harmonics of the perturbation, thereby constraining its possible form. This coupling qualitatively changes the dependence of the sideways wall force on $\gamma\tau_1$, where $\gamma$ is the growth rate of the kink mode and $\tau_1$ is the resistive wall time, compared with the earlier single-harmonic scalings~\cite{Zakharov2008, Zakharov2012, Mironov2015}. For a fixed perturbation amplitude at the plasma surface, the single-wall force vanishes formally in the stationary $\gamma\tau_1 \to 0$ and ideal-wall $\gamma\tau_1 \to \infty$ limits, attaining its maximum at an intermediate value $\gamma\tau_1 = O(1)$. However, actual devices may contain multiple conducting structures that can contribute to the electromagnetic response of the plasma~\cite{Fitzpatrick2023ResistiveWallsITER, Walravens1984JETVacuumVessel, Marchiori2007PassiveConductingStructures, Peruzzo2023RFXmod2Vessel, Pearce2001JETVacuumIntegrity, Uchikawa1994JT60UVacuumVessel, Chen2016EASTPassiveStabilization, Xu2013EASTElectromagneticAnalysis, Ioki1995ITERVacuumVessel, Creely2020SPARCTokamak, Bonifetto2024DTTVacuumVessel, Patel2016RFXmodVacuumBoundary, Patel2021COMPASSUVessel, Yamamoto2021JT60SAStabilizingPlate, Abate2023, Abate2025, Abate2026DoubleWall}. It is therefore natural to extend the original single-wall model~\cite{Mironov2017} to an arbitrary number $N$ of concentric resistive walls. Such an extension is also needed to describe how the walls influence one another and how the force is distributed among them.

We show that, at fixed $\gamma>0$ and a given perturbation amplitude at the plasma surface, adding an outer wall reduces the magnitude of the force on the innermost wall. We illustrate this effect for $N=1,2,3$ using the wall parameters of the RFX-mod device~\cite{Abate2025}. For $N\ge2$, we also identify a critical radius $r_{\mathrm{cr}}$ beyond which the force on an outer wall opposes that on the innermost wall. Thus, the force can change sign at most once as one proceeds from the innermost to the outermost wall. Within the present model, the opposing forces may partially or even completely cancel one another.

In the coincident-wall limit $r_j\to r_1$ for $j=2,\ldots,N$, the collective response of the $N$ thin resistive walls reduces to that of an effective single wall with
\begin{equation}
\label{eq:tau-eff-def}
    \tau_{\mathrm{eff}}
    \equiv
    \sum_{j=1}^{N} \tau_j,
\end{equation}
where the resistive wall time of the $j$-th wall is defined by
\begin{equation}
\label{eq:tau-j-def}
    \tau_j
    \equiv 
    \mu_0 \sigma_j r_j d_j
\end{equation}
with the vacuum magnetic permeability $\mu_0 = 4\pi\times 10^{-7}$ H/m, the $j$-th wall conductivity $\sigma_j$, its minor radius $r_j$, and thickness $d_j$. With the plasma-surface perturbation amplitude held fixed, increasing $\tau_{\mathrm{eff}}$ shifts the force maximum toward smaller $\gamma$ while leaving the peak force unchanged in this limit. 

For $N=2$, we compare our analytical results with those of the double-wall model~\cite{Abate2026DoubleWall}. The two models agree on the force acting on the innermost wall but differ in their predictions for the second. For arbitrary $N$, we assess the consistency of the quasi-cylindrical approximation by comparing the sum of the individual wall forces with the Maxwell-stress integral over the outer surface of the outermost wall.

The remainder of the paper is organized as follows. In Sec.~\ref{sec:preliminaries}, we present a general mathematical formulation for the sideways force acting on the $i$-th wall in a tokamak with $N \ge 1$ resistive walls. In Sec.~\ref{sec:model-of-a-circular-tokamak}, we introduce a simple circular geometry and express the force in a form that requires only the magnetic scalar potential $\varphi$ to be determined explicitly. In Sec.~\ref{sec:field-solutions}, we obtain solutions for $\varphi$ in each vacuum region and derive recursive relations describing the electromagnetic response of the walls. In Sec.~\ref{sec:sideways-force-on-the-plasma-and-mode-coupling}, we derive the relations between perturbation harmonics imposed by condition~\eqref{eq:F_X_pl=0-intro}. In Sec.~\ref{sec:sideways-wallf-rce}, we use this coupling to derive an expression for the sideways force acting on the $i$-th wall in terms of the perturbation amplitude at the plasma surface. We then examine how the force is distributed among the walls, derive the criterion for force reversal, and quantify the departure from force balance across the vacuum gaps. Finally, Sec.~\ref{sec:conclusion} summarizes the main conclusions.


\section{Preliminaries}
\label{sec:preliminaries}

The net electromagnetic force acting on a region occupying a volume $\Omega$ is given by
\begin{equation}
\label{eq:F-EM-def}
\mathbf{F}_{\Omega}
\equiv
\int\limits_{\Omega}
\mathbf{f} \,
\mathrm{d}V,
\end{equation}
where
\begin{equation}
\label{eq:f-EM-def}
\mathbf{f}
\equiv
\rho_e\mathbf{E}
+
\mathbf{j}\times\mathbf{B}. 
\end{equation}
Here $\rho_e$ is the electric charge density, $\mathbf{E}$ is the electric field, $\mathbf{j}$ is the current density, and $\mathbf{B}$ is the magnetic field. In particular, $\Omega=\Omega_{\mathrm{pl}}$ corresponds to the plasma volume, while $\Omega=\Omega_i$ denotes the volume occupied by the $i$-th wall.

As in~\cite{Mironov2015, Mironov2017, Abate2026DoubleWall}, we neglect the electric contribution $\rho_e\mathbf{E}$ compared with the magnetic contribution $\mathbf{j}\times\mathbf{B}$, consistent with the quasi-neutral, non-relativistic regime considered here. Accordingly,~\eqref{eq:F-EM-def} is approximated by
\begin{equation}
\label{eq:F-def}
\mathbf{F}_{\Omega}
= 
\int\limits_{\Omega} (\mathbf{j}\times\mathbf{B}) \mathrm{d}V.
\end{equation}
Neglecting the displacement current, Amp\`ere's law gives
\begin{equation}
\label{eq:ampere-law}
\mathbf{j} 
= 
\frac{1}{\mu_0} \nabla\times\mathbf{B}
\end{equation}
with the vacuum magnetic permeability $\mu_0 = 4\pi\times10^{-7}$ H/m and the magnetic field $\mathbf{B}$ subject to the solenoidal constraint
\begin{equation}
\label{eq:solenoidal-B}
\nabla\cdot\mathbf{B} = 0.  
\end{equation}
Throughout the paper, $\nabla$ denotes the del operator, while $\nabla\times$ and $\nabla\cdot$ represent curl and divergence, respectively.

Direct evaluation of~\eqref{eq:F-def} is generally inconvenient, as it requires explicit knowledge of both $\mathbf{j}$ and $\mathbf{B}$ throughout the volume $\Omega$ (or, using~\eqref{eq:ampere-law}, of $\mathbf{B}$ and its spatial derivatives). In many problems, this information is either unavailable or analytically intractable to reconstruct. It is therefore preferable to recast the integrand in~\eqref{eq:F-def} as the divergence of a tensor, allowing the volume integral over $\Omega$ to be converted into a surface integral over its entire boundary $\partial\Omega$.

Substituting~\eqref{eq:ampere-law} into~\eqref{eq:F-def}, using the solenoidal condition~\eqref{eq:solenoidal-B}, and applying Ostrogradsky's divergence theorem~\cite{Ostrogradsky-1831}, we can equivalently express $\mathbf{F}_{\Omega}$ as a surface integral~\cite{LandauLifshitz-electrodynamics-vol8}
\begin{equation}
\label{eq:F-surface}
    \mathbf{F}_{\Omega} = 
    \frac{1}{\mu_0}
    \oint\limits_{\partial\Omega}
    \left\{
        \mathbf{B}\mathbf{B}
        -
        \frac{\mathbf{B}^2}{2}
        \overleftrightarrow{\mathbf{I}}
    \right\}\cdot\mathrm{d}\mathbf{S}.
\end{equation}
Here $\mathbf{B}\mathbf{B}$ denotes the dyadic product of $\mathbf{B}$ with itself, $\overleftrightarrow{\mathbf{I}}$ is the identity tensor, and $\mathrm{d}\mathbf{S} = \mathbf{n}\,\mathrm{dS}$ is the oriented surface element, with $\mathbf{n}$ being the outward unit normal to $\partial\Omega$.

We now apply the general surface-integral formulation to a tokamak in which the plasma is surrounded by $N$ nested resistive walls. Let $\Omega_i$ denote the volume occupied by the $i$-th wall, where $i\in\{1,\ldots,N\}$. Its boundary consists of the inner and outer surfaces, $\partial\Omega_i = S_i^{\mathrm{in}}\cup S_i^{\mathrm{out}}$. The sideways force acting on the $i$-th wall is obtained by projecting~\eqref{eq:F-surface} onto a fixed unit vector $\mathbf{e}_X$ along the horizontal $X$-direction:
\begin{equation}
\label{F_X-i-w=F_out-F_in}
    F_{X,i}^w 
    \equiv
    \mathbf{F}_{\Omega_i}\cdot\mathbf{e}_X
    =
    F_{X, i}^{\mathrm{out}} - F_{X, i}^{\mathrm{in}},
\end{equation}
where
\begin{equation}
\label{eq:F_X_i_alpha-def}
    F_{X, i}^{\alpha}
    \equiv
    \frac{1}{\mu_0}
    \oint\limits_{S_i^\alpha}
    \left\{
        (\mathbf{B}\cdot\mathbf{e}_X)\mathbf{B}
        -
        \frac{\mathbf{B}^2}{2}\mathbf{e}_X
    \right\}\cdot\mathrm{d}\mathbf{S}_i^\alpha.
\end{equation}
Here the superscript $\alpha=\mathrm{out}$ or $\alpha=\mathrm{in}$ refers to the outer, $S_i^\mathrm{out}$, or inner, $S_i^\mathrm{in}$, surface of the $i$-th wall, respectively. The corresponding oriented surface element is denoted as $\mathrm{d}\mathbf{S}_i^\alpha=\mathbf{n}_i^\alpha\mathrm{dS}_i^\alpha$. The unit normal $\mathbf{n}_i^\alpha$ points away from the plasma on both wall surfaces, which accounts for the minus sign in~\eqref{F_X-i-w=F_out-F_in}. 

We decompose the total magnetic field $\mathbf{B}$ as follows
\begin{equation}
\label{eq:B=B0+b}
    \mathbf{B} 
    = 
    \mathbf{B}_0 
    + 
    \mathbf{b}
\end{equation}
with the time-independent equilibrium field $\mathbf{B}_0$ and a perturbation $\mathbf{b}$. Substituting~\eqref{eq:B=B0+b} into~\eqref{eq:F_X_i_alpha-def} gives
\begin{equation}
\label{eq:F_X_i_three-terms}
\begin{gathered}
    F_{X, i}^\alpha
    =
    \frac{1}{\mu_0}
    \oint\limits_{S_i^\alpha}
    \Bigl\{
        (\mathbf{e}_X\cdot\mathbf{b})\,\mathbf{B}_0
        +
        (\mathbf{e}_X\cdot\mathbf{B}_0)\,\mathbf{b}
        -
        (\mathbf{b}\cdot\mathbf{B}_0)\,\mathbf{e}_X
    \Bigr\}\cdot\mathrm{d}\mathbf{S}_i^\alpha
    \\[0.5em]
    + \
    \frac{1}{\mu_0}
    \oint\limits_{S_i^\alpha}
    \Bigl\{
        (\mathbf{b}\cdot\mathbf{e}_X)\,\mathbf{b}
        -
        \frac{\mathbf{b}^2}{2}\,\mathbf{e}_X
    \Bigr\}\cdot\mathrm{d}\mathbf{S}_i^\alpha
    \\[0.5em]
    + \
    \frac{1}{\mu_0}
    \oint\limits_{S_i^\alpha}
    \Bigl\{
        (\mathbf{B}_0\cdot\mathbf{e}_X)\,\mathbf{B}_0
        -
        \frac{\mathbf{B}_0^2}{2}\,\mathbf{e}_X
    \Bigr\}\cdot\mathrm{d}\mathbf{S}_i^\alpha.
\end{gathered}
\end{equation}
Following~\cite{Mironov2017}, we retain only terms linear in $\mathbf{b}$, while the quadratic terms are neglected under the assumption $|\mathbf{b}|\ll|\mathbf{B}_0|$. The third integral in~\eqref{eq:F_X_i_three-terms} is essentially~\eqref{eq:F_X_i_alpha-def} with $\mathbf{B}=\mathbf{B}_0$. For the configurations considered in~\cite{Mironov2017} and in the present work, the equilibrium current density vanishes outside the plasma. Consequently, the contribution associated only with $\mathbf{B}_0$ is zero, $F_{X, i}^\alpha(\mathbf{B}_0)=0$. Therefore, within the linear approximation adopted here, the analysis focuses on the first integral in~\eqref{eq:F_X_i_three-terms}:
\begin{equation}
\label{eq:F_X_alpha}
    F_{X, i}^{\alpha} 
    =
    \frac{1}{\mu_0}
    \oint\limits_{S_i^\alpha} 
        \{
            (\mathbf{e}_{X}\cdot\mathbf{b})\,\mathbf{B}_{0}
            +
            (\mathbf{e}_{X}\cdot\mathbf{B}_{0})\,\mathbf{b}
            -
            (\mathbf{b}\cdot\mathbf{B}_{0})\,\mathbf{e}_{X}
        \}
        \cdot \mathrm{d}\mathbf{S}_i^\alpha.
\end{equation}
This expression has the same form as Eq.~(13) of~\cite{Mironov2017}. In what follows, the sideways force on the $i$-th wall is calculated by combining~\eqref{F_X-i-w=F_out-F_in} and~\eqref{eq:F_X_alpha}.

The linearized surface-integral expression~\eqref{eq:F_X_alpha} has been obtained without specifying a particular geometry for the plasma or the resistive walls. In the next section, we introduce a circular, large-aspect-ratio tokamak model to evaluate~\eqref{eq:F_X_alpha} explicitly.


\section{Model of a circular tokamak}
\label{sec:model-of-a-circular-tokamak}

\begin{figure}[!t]
    \centering

    \includegraphics[
        width=1\linewidth
    ]{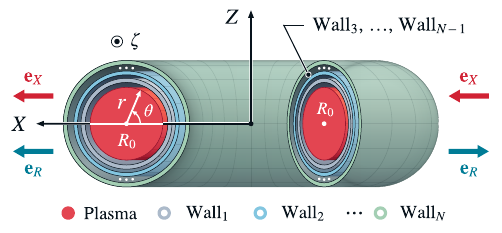}
    
    \caption{Schematic cutaway view of a circular tokamak with a plasma surrounded by $N$ concentric resistive walls, numbered outward from the plasma. The major radius is denoted by $R_0$, while $r$ and $\theta$ are the local polar coordinates in the poloidal plane, with $\theta$ measured from the inboard midplane such that $R=R_0-r\cos\theta$. The Cartesian unit vector $\mathbf{e}_X$ has a fixed direction in space, whereas the cylindrical radial unit vector $\mathbf{e}_R$ varies with the toroidal angle $\zeta$, so that $\mathbf{e}_X\cdot\mathbf{e}_R=\cos\zeta$.}
    \label{fig:Walls_03_End}
\end{figure}

\begin{figure}[p]
    \centering
    
    \includegraphics[
        width=1\linewidth
    ]{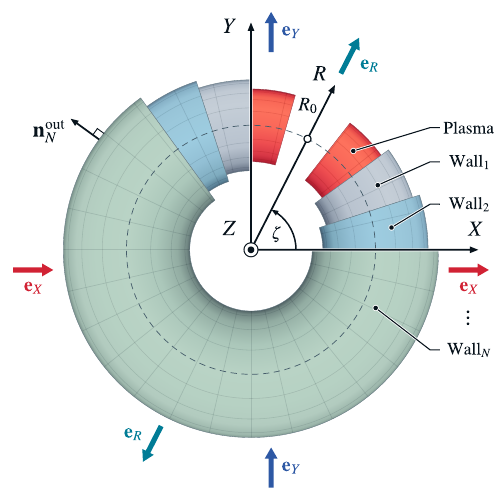}
    
    \caption{Two right-handed coordinate systems, namely cylindrical $(R,\zeta,Z)$ and Cartesian $(X,Y,Z)$ such that $(X,Y) = (R\cos\zeta, R\sin\zeta)$, are shown from the top of the circular tokamak. The green cutaway annulus schematically represents the outer surface of the $N$-th wall with the conductivity $\sigma_N$ and the centerline located at $R=R_0$. The circled dot in the middle corresponds to the axis of rotational symmetry $Z$ pointing out of the page. Two perpendicular black coordinate axes represent positive $+X$ and $+Y$, while the ray $R$, lying between them, indicates the cylindrical radial direction at the specified toroidal angle $\zeta$ measured from $+X$. The short red and blue arrows indicate the fixed Cartesian unit vectors $\mathbf{e}_X=\nabla X$ and $\mathbf{e}_Y=\nabla Y$, respectively. The teal arrows show the cylindrical radial unit vector $\mathbf{e}_R=\nabla R$ at two opposite toroidal locations, illustrating its variation with $\zeta$. The thin black arrow $\mathbf{n}_N^{\mathrm{out}}$ denotes the outward-pointing unit normal to the $N$-th wall surface.}
    \label{fig:Walls_04_Top_cutaway}
\end{figure}

\begin{figure}[p]
    \centering

    \includegraphics[
        width=1\linewidth
    ]{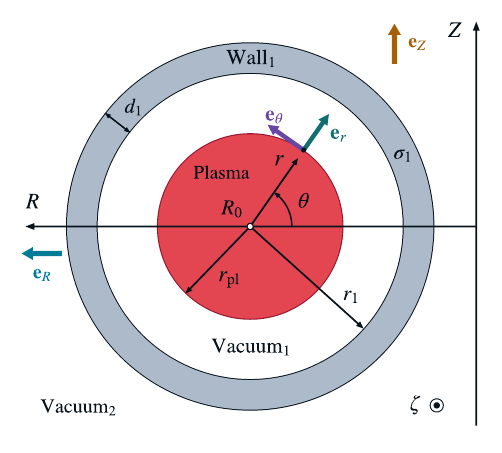}
    
    \caption{Two right-handed coordinate systems, namely $(R,\zeta,Z)$ and quasi-cylindrical $(r,\theta,\zeta)$ such that $(R,Z)=(R_0-r\cos\theta, r\sin\theta)$, are shown in the poloidal cross-section at fixed toroidal angle $\zeta$. The positive direction $+\zeta$ points out of the page, as indicated by the circled dot. The poloidal angle $\theta$ is measured such that $\theta=0$ corresponds to the point closest to the $Z$ axis and $\theta=\pi/2$ to the top of the torus. The red disk, centered at $(R,Z)=(R_0,0)$, represents the plasma of minor radius $r_{pl}$. The gray annulus represents the resistive wall with conductivity $\sigma_1$ and thickness $d_1$, whose inner surface is located at $r=r_1$. The plasma is separated from the innermost wall by a vacuum gap. The regions between successive walls, as well as the region outside the outermost wall, are also assumed to be vacuum. The vertical unit vector $\mathbf{e}_Z=\nabla Z$ is fixed, while the radial unit vector $\mathbf{e}_R = \nabla R$ rotates in the horizontal plane with $\zeta$. The local poloidal basis $\{\mathbf{e}_r, \mathbf{e}_\theta\}$ varies with $\theta$ in the cross-section with $\zeta=const$.}
    \label{fig:Walls_10_Local_basis}
\end{figure}

\begin{figure}[!t]
    \centering

    \includegraphics[
        width=1\linewidth
    ]{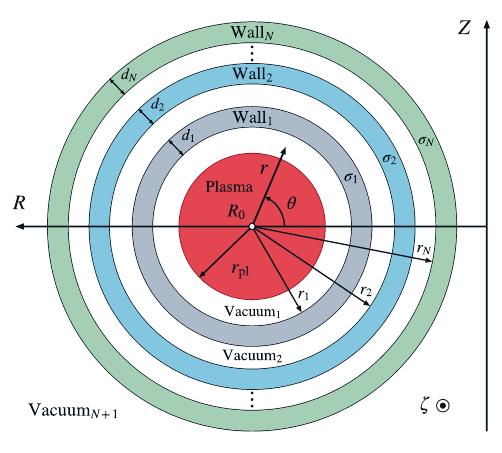}

    \caption{This illustration complements Fig.~\ref{fig:Walls_10_Local_basis} by providing an expanded view of the same poloidal cross-section at fixed toroidal angle $\zeta$. The colored annuli represent the concentric resistive walls, numbered consecutively outward from the plasma. The $i$-th wall has conductivity $\sigma_i$, thickness $d_i$, and an inner surface located at $r=r_i$. The plasma is separated from the innermost wall by a vacuum gap. The space between successive walls and the region outside the $N$-th wall are also assumed to be vacuum. The three dots indicate intermediate walls and vacuum gaps both omitted for clarity. The relative dimensions are not drawn to scale.} 
    \label{fig:Walls_05_Poloidal}
\end{figure}

To evaluate Eq.~\eqref{eq:F_X_alpha}, we consider the circular tokamak geometry illustrated in Figs.~\ref{fig:Walls_03_End}--\ref{fig:Walls_05_Poloidal}. The plasma and the surrounding resistive walls are represented by nested, coaxial tori with circular poloidal cross-sections. All tori share a common centerline at $R=R_0$ and $Z=0$, while their minor radii increase outward from the plasma to the outermost wall.

To express the horizontal unit vector $\mathbf{e}_X$ and the oriented surface element $\mathrm{d}\mathbf{S}_i^\alpha$ entering Eq.~\eqref{eq:F_X_alpha}, we use a right-handed cylindrical coordinate system $(R,\zeta,Z)$. Its origin $(R,Z)=(0,0)$ is located at the geometric center of the tori. The $Z$ axis is directed vertically upward. The radial coordinate $R$ measures the perpendicular distance from the $Z$ axis, while the toroidal angle $\zeta$ is measured counterclockwise from the positive $+X$ axis when viewed from $+Z$. The Cartesian coordinate $X$ is therefore
\begin{equation}
\label{eq:X-axis}
    X = R\cos\zeta.
\end{equation}

To parameterize these circular poloidal cross-sections, we introduce right-handed quasi-cylindrical coordinates $(r,\theta,\zeta)$ such that
\begin{equation}
\label{eq:R-axis}
    R = R_0 - r\cos\theta,
\end{equation}
and
\begin{equation}
\label{eq:Z-rsintheta}
    Z = r\sin\theta.
\end{equation}
Here $r$ is the distance from the common centerline in a plane of constant $\zeta$, while $\theta$ is the poloidal angle defined such that $\theta=0$ corresponds to the point closest to the $Z$ axis and $\theta=\pi/2$ to the top of the torus.

Now we can express the horizontal unit vector $\mathbf{e}_X$ in terms of the cylindrical unit vectors $\mathbf{e}_R=\nabla R$ and $\mathbf{e}_\zeta=R\nabla\zeta$. Taking the gradient of Eq.~\eqref{eq:X-axis} and using $\mathbf{e}_X=\nabla X$ gives 
\begin{equation}
\label{eq:e_X}
    \mathbf{e}_X 
    =
    \mathbf{e}_R \cos\zeta
    - 
    \mathbf{e}_\zeta \sin\zeta.
\end{equation}
Since $\mathbf{e}_X$ is a fixed Cartesian unit vector, we have $\partial\mathbf{e}_X / \partial\zeta = 0$. Together with the orthonormality and right-handed orientation of the cylindrical basis, Eq.~\eqref{eq:e_X} then implies
\begin{equation}
\label{eq:eR/dzeta-ezeta/dzeta}
    \frac{\partial\mathbf{e}_R}{\partial\zeta} = \mathbf{e}_\zeta,
    \qquad
    \frac{\partial\mathbf{e}_\zeta}{\partial\zeta} = -\mathbf{e}_R.
\end{equation}

Similarly, taking the gradient of Eq.~\eqref{eq:R-axis} and using $\mathbf{e}_R=\nabla R$, $\mathbf{e}_r=\nabla r$ and $\mathbf{e}_\theta=r\nabla\theta$, we obtain
\begin{equation}
\label{eq:e_R}
\mathbf{e}_{R}
=
\mathbf{e}_{\theta} \sin\theta 
-
\mathbf{e}_{r} \cos\theta. 
\end{equation}
At fixed $\zeta$, the vector $\mathbf{e}_R$ is independent of $\theta$, so $\partial\mathbf{e}_R / \partial\theta = 0$. Using this condition and the orthonormality and right-handed orientation of the quasi-cylindrical basis, we obtain from~\eqref{eq:e_R}
\begin{equation}
\label{eq:de_r/dtheta-de_theta/dtheta}
    \frac{\partial\mathbf{e}_r}{\partial\theta} = \mathbf{e}_\theta,
    \qquad
    \frac{\partial\mathbf{e}_\theta}{\partial\theta} = -\mathbf{e}_r.
\end{equation}

Substituting Eq.~\eqref{eq:e_R} into Eq.~\eqref{eq:e_X}, we express $\mathbf{e}_X$ in the quasi-cylindrical basis as
\begin{equation}
\label{eq:e_X-def}
\mathbf{e}_X
=
\mathbf{e}_\theta \sin\theta\cos\zeta
-
\mathbf{e}_r \cos\theta\cos\zeta
-
\mathbf{e}_\zeta \sin\zeta.
\end{equation}
This representation allows the projection of any vector onto the $X$ direction to be calculated from its quasi-cylindrical components. We therefore express $\mathbf{b}$, $\mathbf{B}_0$, and $\mathrm{d}\mathbf{S}_i^\alpha$ in the same basis to evaluate Eq.~\eqref{eq:F_X_alpha}.

We start with the surface element $\mathrm{d}\mathbf{S}_i^\alpha$, which, for the circular surfaces considered here, is given by
\begin{equation}
\label{eq:dS-i-alpha}
    \mathrm{d}\mathbf{S}_i^\alpha
    =
    \left(
        \frac{\partial\boldsymbol{\rho}_i^\alpha}{\partial\theta}
        \times
        \frac{\partial\boldsymbol{\rho}_i^\alpha}{\partial\zeta}
    \right)
    \mathrm{d}\theta
    \mathrm{d}\zeta,
\end{equation}
where $\boldsymbol{\rho}_i^\alpha$ denotes the position vector $\boldsymbol{\rho}$ restricted to the surface $S_i^\alpha$. Since the poloidal and toroidal arc-length elements are $r_i^\alpha d\theta$ and $R_i^\alpha d\zeta$, respectively, we write
\begin{equation}
    \dfrac{\partial\boldsymbol{\rho}_i^\alpha}{\partial\theta} = r_i^\alpha\mathbf{e}_\theta,
    \qquad
    \dfrac{\partial\boldsymbol{\rho}_i^\alpha}{\partial\zeta} = R_i^\alpha\mathbf{e}_\zeta.
\end{equation}
Substituting these into Eq.~\eqref{eq:dS-i-alpha} yields
\begin{equation}
\label{eq:dS_i_alpha}
    \mathrm{d}\mathbf{S}_{i}^{\alpha} 
    = 
    \mathbf{e}_r r_{i}^{\alpha} R_i^\alpha\mathrm{d}\theta \mathrm{d} \zeta,
\end{equation}
with $R_i^\alpha=R_0-r_i^\alpha\cos\theta$ and the unit normal $\mathbf{n}_i^{\alpha}=\mathbf{e}_r$ pointing outward from the plasma. Note that the orientation of $\mathbf{n}_{i}^{\alpha}$ is consistent with the convention specified immediately after Eq.~\eqref{eq:F_X_i_alpha-def}.

Introducing the dimensionless inverse aspect ratio
\begin{equation}
\label{eq:inverse-aspect-ratio}
    \epsilon_i^\alpha 
    \equiv 
    r_i^\alpha / R_0
\end{equation}
and substituting $R_i^\alpha=R_0-r_i^\alpha\cos\theta$ into Eq.~\eqref{eq:dS_i_alpha}, we obtain the exact decomposition
\begin{equation}
\label{eq:dS-decomposition}
    \mathrm{d}\mathbf{S}_i^\alpha 
    =
    \mathrm{d}\mathbf{S}_{q, i}^\alpha 
    +
    \epsilon_i^\alpha \mathrm{d}\mathbf{S}_{tc, i}^\alpha,
\end{equation}
where the quasi-cylindrical surface element is defined by
\begin{equation}
\label{eq:dS-quasi-cylinder}
    \mathrm{d}\mathbf{S}_{q,i}^\alpha 
    \equiv
    \mathbf{e}_r r_i^\alpha R_0 
    \mathrm{d}\theta
    \mathrm{d}\zeta
\end{equation}
and the toroidal correction by
\begin{equation}
\label{eq:dS-toroidal-correction}
    \mathrm{d}\mathbf{S}_{tc, i}^\alpha 
    \equiv
    -\cos\theta\mathrm{d}\mathbf{S}_{q, i}^\alpha.
\end{equation}
For $\epsilon_i^\alpha\ll1$, the quasi-cylindrical surface element provides the leading-order approximation.

To evaluate the force integral consistently through first order in $\epsilon_i^\alpha$, we expand the equilibrium magnetic field $\mathbf{B}_0$ and the perturbation $\mathbf{b}$ as
\begin{equation}
\label{eq:B0+epsB01}
    \mathbf{B}_0 
    = 
    \mathbf{B}_{0}^{(0)}
    +
    \epsilon_i^\alpha \mathbf{B}_{0}^{(1)}
\end{equation}
and
\begin{equation}
\label{eq:b0+epsb1}
    \mathbf{b}
    =
    \mathbf{b}^{(0)}
    +
    \epsilon_i^\alpha \mathbf{b}^{(1)}.
\end{equation}
Unlike the exact surface-element decomposition~\eqref{eq:dS-decomposition}, these expansions are truncated at first order. The superscripts $(0)$ and $(1)$ denote the leading quasi-cylindrical terms and the first-order toroidal corrections, respectively. 

\begin{figure}[!t]
    \centering

    \includegraphics[
        width=1\linewidth
    ]{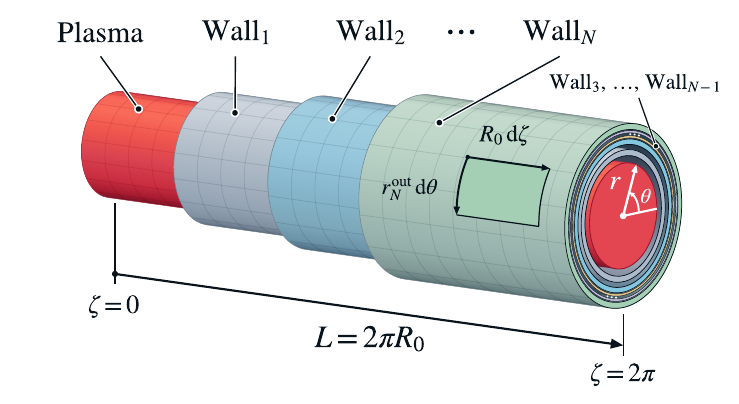}
    
    \caption{Quasi-cylindrical representation of a circular tokamak with the plasma surrounded by $N$ coaxial resistive walls. The toroidal coordinate $\zeta$ is mapped onto the axial coordinate $R_0\zeta$, with one toroidal revolution corresponding to an axial period of $L=2\pi R_0$, where $R_0$ is the major radius of the tokamak. The coordinates $r$ and $\theta$ are the radial and poloidal coordinates, respectively. The shaded patch on the outer surface of the $N$-th wall represents the infinitesimal surface element $\mathrm{d}S_{q,N}^{\mathrm{out}}=r_N^{\mathrm{out}}R_0\,\mathrm{d}\theta\,\mathrm{d}\zeta$. For clarity, the walls are partially cut away to reveal the underlying structure.}
    \label{fig:quasi-cylinder}
\end{figure}

Substituting these field expansions and the decomposition of the surface element~\eqref{eq:dS-decomposition} into~\eqref{eq:F_X_alpha} and retaining only terms through first order in $\epsilon_i^\alpha$ gives
\begin{equation}
\label{eq:force-T}
    F_{X, i}^\alpha
    =
    T_{q, i}^{\alpha;(0, 0)}
    +
    \epsilon_i^\alpha 
    \left( 
        T_{tc, i}^{\alpha;(0,0)} 
        + 
        T_{q, i}^{\alpha;(1, 0)} 
        + 
        T_{q, i}^{\alpha;(0,1)}
    \right).
\end{equation}
The first term is the purely quasi-cylindrical contribution, while the next three first-order terms arise from surface-element, equilibrium-field, and perturbation-field corrections, respectively. The corresponding surface integrals are defined by
\begin{equation}
\label{eq:T-definition}
    T_{\beta, i}^{\alpha;(j, k)}
    \equiv
    \frac{1}{\mu_0}
    \oint\limits_{S_i^\alpha}
    \left\{
        (\mathbf{e}_X\cdot\mathbf{b}^{(k)})\,\mathbf{B}_{0}^{(j)}
        +
        (\mathbf{e}_X\cdot\mathbf{B}_{0}^{(j)})\,\mathbf{b}^{(k)}
        -
        (\mathbf{b}^{(k)}\cdot\mathbf{B}_{0}^{(j)})\,\mathbf{e}_X    
    \right\}
    \cdot\mathrm{d}\mathbf{S}_{\beta, i}^\alpha.
\end{equation}
Here $\beta=q$ selects the quasi-cylindrical surface element~\eqref{eq:dS-quasi-cylinder}, whereas $\beta=tc$ identifies the use of the toroidal correction~\eqref{eq:dS-toroidal-correction}. The superscript $\alpha=\mathrm{in}$ or $\alpha=\mathrm{out}$ refers to the surface $S_i^\alpha$ on which the integral is evaluated. The pair $(j,k)$ specifies the orders of the equilibrium and perturbation fields, respectively. The expansion is applied separately to the outer and inner surfaces, and their force contributions are subtracted to obtain the sideways force acting on the $i$-th wall $F_{X, i}^w$ given by~\eqref{F_X-i-w=F_out-F_in}.

An attempt to incorporate selected first-order toroidal corrections into the sideways force calculation for a single resistive wall was made in~\cite{Martynov2020}, but it did not account for all the contributions appearing in~\eqref{eq:force-T} and~\eqref{eq:T-definition}. The resulting analytical expression of~\cite{Martynov2020} was criticized in~\cite{Comment-Pustovitov2020}, after which the authors proposed a modified field prescription in their response~\cite{Martynov2020Response} and subsequently employed it in~\cite{MartynovDrozdov2020}. However, it was demonstrated in~\cite{Mironov2026-on-magnetic-fields} that the original prescription~\cite{Martynov2020}, when interpreted as a complete equilibrium magnetic field in vacuum, is inconsistent with Maxwell's equations, while the proposed modification~\cite{Martynov2020Response} does not specify the additional field corrections required for consistency. Consequently, the use of this modification in the Appendix of~\cite{MartynovDrozdov2020} does not resolve the underlying inconsistency, and a self-consistent analytical treatment of the first-order toroidal corrections remains to be established within this approach.

We defer a systematic treatment of toroidicity to future work and focus here on extending the quasi-cylindrical model~\cite{Mironov2017} (see Fig.~\ref{fig:quasi-cylinder}) to an arbitrary number of resistive walls. Without assuming that the neglected terms are small relative to the leading contribution, we follow the approach of~\cite{Mironov2017} and retain only the leading contribution in~\eqref{eq:force-T}. We therefore evaluate only 
\begin{equation}
\label{eq:F_X-i-T_q-i}
    F_{X, i}^\alpha
    =
    T_{q, i}^{\alpha;(0, 0)},
\end{equation}
where $T_{q,i}^{\alpha; (0,0)}$ is given by~\eqref{eq:T-definition} with $\beta=q$ and $(j,k)=(0,0)$. The first of them shows that the integration is performed over the surface element~\eqref{eq:dS-quasi-cylinder}, while the second means that further calculations require explicit expressions for $\mathbf{B}_0^{(0)}$ and $\mathbf{b}^{(0)}$ within the adopted quasi-cylindrical approximation.

With the latter and the fact that the equilibrium plasma boundary is a magnetic surface, $B_{0r}^{(0)}=0$ (see details in~\cite{Shafranov1963, Mukhovatov1971}). Combining this with the absence of equilibrium currents outside the plasma, we write
\begin{equation}
\label{eq:B-0-def}
    \mathbf{B}_0^{(0)}
    =
    B_{0\theta}\mathbf{e}_\theta
    +
    B_{0\zeta}\mathbf{e}_\zeta,
\end{equation}
where $rB_{0\theta}$ and $B_{0\zeta}$ are constants outside the plasma. These relations are specific to $\mathbf{B}_0^{(0)}$ and are not imposed on $\mathbf{b}^{(0)}$. In particular, the latter may have a nonzero radial component, so
\begin{equation}
\label{eq:perturbation-leading-order}
    \mathbf{b}^{(0)}
    =
    b_r\mathbf{e}_r
    +
    b_\theta\mathbf{e}_\theta
    +
    b_\zeta\mathbf{e}_\zeta.
\end{equation}

Since the vacuum regions contain no currents, the magnetic perturbation satisfies $\nabla\times\mathbf{b}^{(0)}=\mathbf{0}$. It is therefore convenient to introduce $\varphi$ such that $\mathbf{b}^{(0)} = \nabla\varphi$. This representation remains applicable arbitrarily close to each wall surface from the adjacent vacuum region, since the walls are separated from the plasma and from one another by vacuum gaps, and the space behind the outermost wall is also treated as vacuum. Thus, $\mathbf{b}^{(0)}$ at a wall surface can be evaluated as a one-sided limit of the corresponding vacuum solution, without extending the potential representation into the resistive wall itself.

In evaluating the geometrical factors and equilibrium quantities, we adopt the thin-wall approximation $r_i^{\mathrm{in}}=r_i\simeq r_i^{\mathrm{out}}$, while retaining distinct one-sided values of the perturbed magnetic field. Combining these and~\eqref{eq:B-0-def}--\eqref{eq:perturbation-leading-order} with~\eqref{eq:F_X-i-T_q-i}, we obtain
\begin{equation}
\label{eq:F_X_i_alpha}
    \begin{aligned}
        F_{X,i}^{\alpha}
        &=
        \mu_{0}^{-1}R_0 B_{0\theta}(r_i)
        \oint\limits_{S_i^\alpha}
        \left\{
            r \varphi' \sin\theta \cos\zeta
            -
            q R_0 \varphi' \sin\zeta
        \right. \\
        &\qquad\left.
            +
            (\varphi_\theta + q \varphi_\zeta) \cos\theta \cos\zeta
        \right\}
        \mathrm{d}\theta
        \mathrm{d}\zeta.
    \end{aligned}
\end{equation}
Here all quantities in the integrand are evaluated on the surface $S_i^\alpha$. The latter with $\alpha=\mathrm{out}$ or $\alpha=\mathrm{in}$ stands for the outer or inner surface of the $i$-th wall, respectively. The poloidal $\theta$ and toroidal $\zeta$ angles both range over $[0, 2\pi]$. The prime denotes the derivative with respect to $r$, while the derivatives with respect to $\theta$ and $\zeta$ are denoted by the corresponding subscripts. We have also introduced 
\begin{equation}
    q
    \equiv 
    \frac{r B_{0\zeta}}
         {R_0 B_{0\theta}},
\end{equation}
which is the standard safety factor. Hereafter, $q_i\equiv q(r_i)$ and $q_{pl}\equiv q(r_{pl})$.

\begin{figure}[!t]
    \centering

    \includegraphics[
        width=1\linewidth
    ]{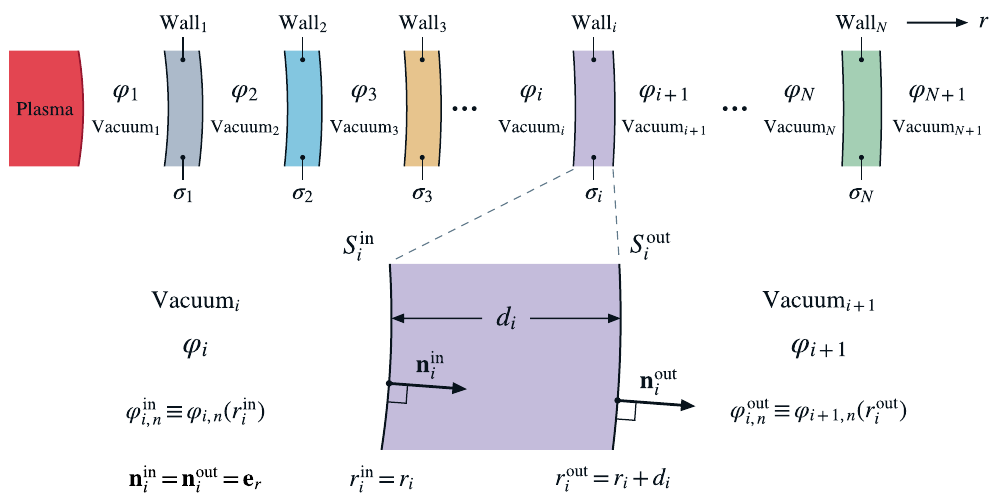}

    \caption{Schematic representation of the radial arrangement of $N$ resistive walls and $N+1$ vacuum regions. Both the walls and the vacuum regions are numbered in the direction of increasing $r$. The $i$-th wall, characterized by the electrical conductivity $\sigma_i$ and thickness $d_i$, separates the $i$-th and $(i+1)$-th vacuum regions, in which the magnetic scalar potentials are denoted by $\varphi_i$ and $\varphi_{i+1}$, respectively. The enlarged view of the $i$-th wall shows its inner and outer surfaces, $S_i^{\mathrm{in}}$ and $S_i^{\mathrm{out}}$, located at $r_i^{\mathrm{in}}=r_i$ and $r_i^{\mathrm{out}}=r_i + d_i$, respectively. The corresponding unit normals are both chosen to point away from the plasma, so that $\mathbf{n}_i^{\mathrm{in}} = \mathbf{n}_i^{\mathrm{out}}=\mathbf{e}_r$. The boundary values of the amplitude of the $(1,n)$ helical harmonic of the magnetic scalar potential on the vacuum side of each surface are denoted by $\varphi_{i,n}^{\mathrm{in}}\equiv\varphi_{i,n}(r_i^{\mathrm{in}})$ and $\varphi_{i,n}^{\mathrm{out}}\equiv\varphi_{i+1,n}(r_i^{\mathrm{out}})$.} 
    \label{fig:N-wall-poloidal_cross_section}
\end{figure}

Since our main goal here is to extend the original single-wall model~\cite{Mironov2017} to an arbitrary number of resistive walls, we retain the same two helical harmonics with $(m,n)=(1,\pm1)$. Accordingly, in the $i$-th vacuum region, we write 
\begin{equation}
\label{eq:phi-system}
    \varphi_i
    =
    \varphi_{i, 1} \sin(\theta - \zeta)
    +
    \varphi_{i, -1} \sin(\theta + \zeta),
\end{equation}
where $\varphi_{i,1}$ and $\varphi_{i,-1}$ are the amplitudes for $(m,n)=(1,1)$ and $(m,n)=(1,-1)$, respectively. Substituting~\eqref{eq:phi-system} into~\eqref{eq:F_X_i_alpha} gives
\begin{equation}
\label{eq:F_X_i-alpha}
    F_{X,i}^\alpha
    =
    \pi^2\mu_{0}^{-1} R_0 B_{0\theta}(r_i) 
    \left\{
        r_{i}(\varphi'_{i,1} + \varphi'_{i,-1})^\alpha
        + 
        (1 - q_i) \varphi_{i,1}^{\alpha}
        +
        (1 + q_{i}) \varphi_{i,-1}^{\alpha}
    \right\}.
\end{equation}
When this expression is evaluated at $\alpha=\mathrm{in}$ or $\alpha=\mathrm{out}$, we should use $\varphi_{i,n}^{\mathrm{in}}\equiv\varphi_{i,n}(r_i^{\mathrm{in}})$ or $\varphi_{i,n}^{\mathrm{out}}\equiv\varphi_{i+1,n}(r_i^{\mathrm{out}})$, respectively. See Fig.~\ref{fig:N-wall-poloidal_cross_section} for additional notation clarification.

It should be noted that the term proportional to $\varphi'\sin\zeta$ in~\eqref{eq:F_X_i_alpha} makes no contribution to~\eqref{eq:F_X_i-alpha} by virtue of the particular choice of perturbation in~\eqref{eq:phi-system}. The restriction to these two harmonics used after~$(10)$ in~\cite{Abate2026DoubleWall} does not follow from the circularity of the cross-sections alone. The role of the quasi-cylindrical approximation in this restriction is explicitly acknowledged in the last paragraph of Sec.~IV of~\cite{Pustovitov-2022}.

The inclusion of toroidal corrections to the perturbed magnetic field may give rise to additional poloidal harmonics even for circular cross-sections. For example, the appearance of the $m=0$ and $m=2$ sidebands of the internal $m=1$ kink mode due to toroidicity is discussed in~\cite{deBlank2015}. Of particular interest in the present problem is the $(m,n)=(0,1)$ harmonic, since its contribution to the individual surface integrals in~\eqref{eq:F_X_i_alpha} is proportional to the strong equilibrium toroidal magnetic field $B_{0\zeta}$ (see also~$(18)$ in~\cite{Mironov2017}). Consequently, even if the relative amplitude of this harmonic in $b_r$ is of order $r/R_0$, its contribution may be of the same order as those retained in~\eqref{eq:F_X_i-alpha}, since $B_{0\zeta}/B_{0\theta}=qR_0/r$ with $q=O(1)$.

Since $\mathbf{b}_i^{(0)} = \nabla\varphi_i$, the solenoidal condition $\nabla\cdot\mathbf{b}_i^{(0)}=0$ reduces to the Laplace equation
\begin{equation}
\label{eq:Laplace-equation}
    \nabla^2\varphi_i = 0
\end{equation}
in the $i$-th vacuum region. Here $\nabla^2$ denotes the Laplace-Beltrami operator given by
\begin{equation}
\label{eq:Laplace-operator}
    \nabla^2
    \equiv
    \frac{1}{\sqrt{g}}
    \frac{\partial}{\partial q^k}
    \left(
        \sqrt{g} g^{kj} \frac{\partial}{\partial q^j}
    \right),
\end{equation}
where the summation over repeated indices is implied. The notations are as follows:
\begin{equation}
\label{eq:g-det}
    g = \mathrm{det}[g_{kj}]
\end{equation}
with the metric-tensor components $g_{kj}$ defined by
\begin{equation}
\label{eq:g_kj-def}
    g_{kj} 
    \equiv 
    \frac{\partial\boldsymbol{\rho}}{\partial q^k}
    \cdot
    \frac{\partial\boldsymbol{\rho}}{\partial q^j}.
\end{equation}
The position vector is denoted as $\boldsymbol{\rho}$, while the curvilinear coordinates $q^k$ are specialized to the right-handed quasi-cylindrical coordinate system $(r,\theta,\zeta)$ as
\begin{equation}
\label{eq:q-coordinates-def}
    (q^1,q^2,q^3) = (r,\theta,\zeta).
\end{equation}

Following the reasoning of~\cite{Mironov2017}, we next derive and solve a quasi-cylindrical reduction of~\eqref{eq:Laplace-equation} subject to the continuity and the resistive-wall jump boundary conditions.


\section{Vacuum field solutions and resistive-wall boundary conditions}
\label{sec:field-solutions}

We start solving the Laplace equation~\eqref{eq:Laplace-equation} by finding the explicit form of the operator $\nabla^2$ defined by~\eqref{eq:Laplace-operator}. For this purpose, we need to compute both $g_{kj}$ and $g^{kj}$. Substituting the position vector
\begin{equation}
    \boldsymbol{\rho} 
    \equiv
    \begin{pmatrix}
        X\\Y\\Z
    \end{pmatrix}
    =
    \begin{pmatrix}
        R\cos\zeta\\
        R\sin\zeta\\
        r\sin\theta 
    \end{pmatrix}
\end{equation}
with $R=R_0-r\cos\theta$ into~\eqref{eq:g_kj-def} for every pair of indices $(k,j)$ with coordinates $q^k$ as in~\eqref{eq:q-coordinates-def} gives
\begin{equation}
\label{eq:g-down-kj}
    \begingroup
    \setlength{\arraycolsep}{5pt}
    \renewcommand{\arraystretch}{1.3}
    [g_{kj}]
    =
    \begin{pmatrix}
        1 & 0 & 0 \\
        0 & r^2 & 0 \\
        0 & 0 & R^2
    \end{pmatrix}.
    \endgroup
\end{equation}
This matrix is diagonal as one would expect for the right-handed orthogonal coordinate system. A similar argument allows us to write
\begin{equation}
\label{eq:g-ij-def}
    g^{kj} = h_k^{-2} \delta^{kj},
\end{equation}
where the Lamé coefficients are defined as $h_k=\sqrt{g_{kk}}$ (no summation over repeated $k$) or, explicitly,
\begin{equation}
\label{eq:lame-coeff}
    h_1 = 1,
    \qquad
    h_2 = r,
    \qquad
    h_3 = R,
\end{equation}
and $\delta^{kj}$ is the standard Kronecker delta~\cite{Kronecker1868}. The latter equals $1$ if $k=j$ and $0$ otherwise. Combining~\eqref{eq:g-down-kj}--\eqref{eq:lame-coeff} yields
\begin{equation}
\label{eq:g-up-kj}
    \begingroup
    \setlength{\arraycolsep}{5pt}
    \renewcommand{\arraystretch}{1.5}
    [g^{kj}]
    =
    \begin{pmatrix}
        1 & 0              & 0              \\
        0 & \dfrac{1}{r^2} & 0              \\
        0 & 0              & \dfrac{1}{R^2}
    \end{pmatrix}.
    \endgroup
\end{equation}
The matrix product of $[g_{kj}]$ and $[g^{kj}]$ gives the identity matrix as it should.

With~\eqref{eq:g-down-kj} and~\eqref{eq:g-up-kj},~\eqref{eq:Laplace-operator} finally transforms into
\begin{equation}
\label{eq:operator-Delta-tor}
    \nabla^2 
    = 
    \frac{1}{rR}
    \left[
        \frac{\partial}{\partial r}\left(rR\frac{\partial}{\partial r}\right)
        +
        \frac{\partial}{\partial\theta}\left(\frac{R}{r}\frac{\partial}{\partial\theta}\right)
        +
        \frac{\partial}{\partial\zeta}\left(\frac{r}{R}\frac{\partial}{\partial\zeta}\right)
    \right].
\end{equation}
This is the full toroidal form of the Laplace-Beltrami operator in the toroidal geometry considered. Variables $r$ and $R$ entering~\eqref{eq:operator-Delta-tor} are restricted to the vacuum region of interest. The relation $r/R_0$ defines an inverse aspect ratio of a tokamak. Assuming that $R\to R_0$ or, in other words, $r/R_0\ll 1$, operator $\nabla^2$ reduces to
\begin{equation}
\label{eq:delta-symbol-quasi}
    \nabla^2_q
    =
    \frac{1}{r}
    \frac{\partial}{\partial r} \left(r\frac{\partial}{\partial r}\right)
    +
    \frac{1}{r^2}\frac{\partial^2}{\partial\theta^2}
    +
    \frac{1}{R_0^2}\frac{\partial^2}{\partial\zeta^2}.
\end{equation}
This is a so-called quasi-cylindrical approximation of~\eqref{eq:operator-Delta-tor}. Setting therefore $\nabla^2=\nabla_q^2$ in~\eqref{eq:Laplace-equation} gives
\begin{equation}
\label{eq:laplace-quasi}
    \nabla^2_q \varphi_i = 0.
\end{equation}

With $b_{r}^{1,1}(r_{pl})=\varphi'_{1,1}(r_{pl})$ prescribed at the plasma boundary, we seek to relate the magnetic scalar potentials $\varphi_i$ and $\varphi_1$. To this end, Eq.~\eqref{eq:laplace-quasi} is solved separately in the vacuum regions on either side of the $i$-th wall, and the resulting solutions are matched by imposing the continuity
\begin{equation}
\label{eq:continuity-condition}
    [\varphi_{i,n}'] = 0
\end{equation}
and the resistive-wall jump
\begin{equation}
\label{eq:jump-condition}
    [\varphi_{i,n}''] = \frac{\gamma_n\tau_i}{r_i}\varphi'_{i,n}(r_i)
\end{equation}
boundary conditions. Here $\gamma_n$ denotes a non-rotating kink growth rate of the $(m,n)=(1,n)$ harmonic, with $n=\pm1$. These matching conditions are equivalent to~$(13)$ of~\cite{Pustovitov-2001} together with the continuity of the radial magnetic field and correspond to~$(37)$--$(40)$ of~\cite{Pustovitov2021Rotating} in the non-rotating limit.

Equations~\eqref{eq:continuity-condition} and~\eqref{eq:jump-condition} require the $i$-th resistive wall to be both geometrically and electromagnetically thin. The former implies $d_i\ll r_i$, while the latter necessitates $\gamma_n\tau_i\ll r_i/d_i$. Here $\gamma_n$ is the growth rate of a non-rotating $(m,n)$ kink perturbation $\propto\exp(\gamma_n t)$ with time $t$ and $\tau_i=\mu_0 \sigma_i r_i d_i$ is the resistive wall time of the $i$-th wall. The prime denotes the derivative with respect to $r$ such that $\varphi'_{i,n}=\partial\varphi_{i,n}/\partial r$ and $\varphi''_{i,n}=\partial^2\varphi_{i,n}/\partial r^2$. Both brackets in~\eqref{eq:continuity-condition} and~\eqref{eq:jump-condition} should read as $[u_{i,n}]=u_{i+1,n}(r_i)-u_{i,n}(r_i)$.  

For the two harmonics retained in~\eqref{eq:phi-system}, the ratio of the toroidal to the poloidal derivative term in~\eqref{eq:delta-symbol-quasi} is $r^2/R_0^2$. Consequently, for $r\ll R_0$, the last term in~\eqref{eq:delta-symbol-quasi} can be neglected. In the absence of external perturbation sources, we retain only the decaying solution $\varphi_{N+1,n}\propto r^{-1}$ in the vacuum region outside the outermost wall. The solution of the resulting reduced equation subject to the boundary conditions~\eqref{eq:continuity-condition} and~\eqref{eq:jump-condition} then takes the following form for $i=1,\ldots,N$:
\begin{equation}
\label{eq:phi-internal}
    \varphi_{i, n} (r)
    =
    -r_i
    \left[
        x_i^{-1} + 0.5\Gamma_{i,n}(x_i^{-1} + x_i)
    \right] 
    b_{r}^{i,n}(r_i),
\end{equation}
where $x_i\equiv r/r_i$ and $b_{r}^{i,n}(r_i)=\varphi_{i,n}'(r_i)$ with $n=\pm1$. Here $\Gamma_{i,n}$ is, by construction, the same quantity as discussed in the studies on Resistive Wall Modes (RWMs)~\cite{Pustovitov-2001, Pustovitov2012a, Pustovitov2015-stability, Pustovitov2004, Pustovitov2012b, PustovitovYanovskiy2013, Pustovitov2011, Pustovitov2008} and in sideways force-related works~\cite{Mironov2015, Mironov2017, Abate2026DoubleWall, Pustovitov2021Rotating, Pustovitov-2022}. But now $\Gamma_{i,n}$ is expressed by the recursive relation
\begin{equation}
\label{eq:Gamma-recurrence}
        \Gamma_{i,n} = 
        \gamma_n\tau_i +
        \dfrac{\kappa_{i+1}^2\Gamma_{i+1, n}}
        {1+\beta_{i+1}\Gamma_{i+1, n}},
        \qquad
        i=1,\ldots,N-1,
\end{equation}
where terminal conditions are given by
\begin{equation}
\label{eq:gamma-terminal-conditions}
\Gamma_{N,n}=\gamma_n\tau_N,
\qquad
\Gamma_{N+1, n}=0.    
\end{equation}
Here
\begin{equation}
\label{eq:beta-def}
    \beta_{i}=0.5(1-\kappa_{i}^2),
    \qquad
    i=1,\ldots,N,
\end{equation}
with
\begin{equation}
\label{eq:kappa-def}
    \kappa_{i}\equiv r_{i-1}/r_{i}
\end{equation}
and $r_0\equiv r_{pl}$ denoting the plasma minor radius.

As follows from~\eqref{eq:Gamma-recurrence}--\eqref{eq:gamma-terminal-conditions}, a single-wall configuration gives $\Gamma_{1,n}=\gamma_n\tau_1$ in the plasma-wall gap while $\Gamma_{2,n}=0$ in the outer space behind the wall. This result agrees with~\cite{Mironov2015, Mironov2017}, up to a change in notation. Similarly, for a two-wall system, the expression for $\Gamma_{1,n}$ coincides with~$(30)$ of~\cite{Pustovitov-2001} for $m=1$ in the absence of active feedback. For a fixed $i$ and a fixed $\gamma_n > 0$, $\Gamma_{i,n}$ is a strictly increasing function of the number of additional resistive walls placed outside the existing ones.

Using~\eqref{eq:continuity-condition}--\eqref{eq:kappa-def} we can reduce the expression~\eqref{F_X-i-w=F_out-F_in} for the sideways force acting on the $i$-th resistive wall. Evaluating~\eqref{eq:F_X_i-alpha} for $\alpha=\mathrm{out}$ and $\alpha=\mathrm{in}$ separately and taking the difference between the resulting expressions transforms~\eqref{F_X-i-w=F_out-F_in} into
\begin{equation}
\label{eq:sideways-force-on-i-th-wall-through-C}
    F_{X,i}^{w} =
    \mu_{0}^{-1}\pi^2R_0r_iB_{0\theta}(r_i)\{C_{i,1} + C_{i,-1}\},
\end{equation}
where
\begin{equation}
\label{eq:C-def}
    C_{i,n}\equiv(1-nq_i)\gamma_{n} \tau_i b_{r}^{i,n}
\end{equation}
with $n=\pm1$ and the amplitudes $b_{r}^{i,n}\propto\mathrm{exp}(\gamma_{n} t)$ evaluated at $S_{i}^{\mathrm{in}}$. 

Expressing~\eqref{eq:sideways-force-on-i-th-wall-through-C}--\eqref{eq:C-def} through the given $b_{r}^{1,1}(r_{pl})$ requires propagating $b_{r}^{i,n}$ successively through the regions separating the plasma and the $i$-th wall. For this purpose, differentiating~\eqref{eq:phi-internal} with respect to $r$ and subsequently setting $r=r_{i-1}$ gives
\begin{equation}
\label{eq:b_r_(i,n)}
    b_{r}^{i,n}(r_{i-1}) 
    = 
    D_{i}(\gamma_n) b_{r}^{i,n}(r_i),
\end{equation}
where
\begin{equation}
\label{eq:Dk}
    D_{i}(\gamma_n)
    \equiv
    \left[1 + 0.5\Gamma_{i,n}(1 - \kappa_i^2)\right]\kappa_i^{-2}.
\end{equation}
Within the framework of the present model, $b_{r}^{i,n}$ is continuous across each thin wall. The relation~\eqref{eq:b_r_(i,n)} can therefore be applied successively to proceed from the $i$-th wall inward to the plasma surface as follows
\begin{equation}
\label{eq:br-ri-br-rpl}
    b_{r}^{i, n}(r_i)
    = 
    \cfrac{
    b_{r}^{1, n}(r_{pl})
    }{
    \prod\limits_{l = 1}^{i} D_{l}(\gamma_n)
    }.
\end{equation}
This result, together with~\eqref{eq:sideways-force-on-i-th-wall-through-C}--\eqref{eq:C-def}, allows us to express $F_{X,i}^{w}$ in terms of $b_{r}^{1,1}(r_{pl})$ and $b_{r}^{1,-1}{(r_{pl})}$. Since only $b_{r}^{1,1}(r_{pl})$ is prescribed, the evolution of $b_{r}^{1,-1}(r_{pl})$ is constrained by the plasma-wall force balance. To establish the relation between the two modes, we now turn to the evaluation of the sideways force on the plasma.


\section{Sideways force on the plasma and mode coupling}
\label{sec:sideways-force-on-the-plasma-and-mode-coupling}

The plasma-wall force balance implies that an accurate evaluation of the sideways force on the wall requires a proper account of the force on the plasma. To estimate the latter, we start with the plasma momentum and continuity equations~\cite{LandauLifshitz-electrodynamics-vol8, LandauLifshitz-fluid-mechanics-vol6, LifshitzPitaevskii-physical-kinetics-vol10}
\begin{equation}
\label{eq:plasma-motion-def}
    \rho\left(\frac{\partial\mathbf{v}}{\partial t} + (\mathbf{v}\cdot\nabla)\,\mathbf{v}\right) = \mathbf{f} - \nabla\cdot\mathbf{P},
\end{equation}
\begin{equation}
\label{eq:plasma-continuity-def}
    \frac{\partial\rho}{\partial t} + \nabla\cdot(\rho\,\mathbf{v}) = 0.
\end{equation}
Here $\rho$ is the plasma mass density, $\mathbf{v}$ is the macroscopic plasma velocity, $\mathbf{P}$ is the full plasma pressure tensor of rank two, and $\mathbf{f}$ is the electromagnetic force density defined by~\eqref{eq:f-EM-def}.

Integrating~\eqref{eq:plasma-continuity-def} over the fixed volume $\Omega_{\mathrm{in}}$ enclosed by the innermost wall surface $S_{1}^{\mathrm{in}}$ and subsequently applying Ostrogradsky's divergence theorem~\cite{Ostrogradsky-1831} gives
\begin{equation}
\label{eq:plasma-mass-flux}
    \frac{dm_{\mathrm{pl}}}{dt} 
    + 
    \oint\limits_{S_{1}^{\mathrm{in}}} \rho\,\mathbf{v}\cdot \mathrm{d}\mathbf{S}_{1}^{\mathrm{in}} 
    = 0,
\end{equation}
where
\begin{equation}
\label{eq:plasma-mass-def}
    m_{\mathrm{pl}} \equiv \int\limits_{\Omega_{\mathrm{in}}} \rho\,\mathrm{d}V 
\end{equation}
is the total plasma mass. Equation~\eqref{eq:plasma-mass-flux} can be used in both scenarios with and without plasma-wall contact. When the plasma is not in contact with the innermost wall, $\rho=0$ on $S_{1}^{\mathrm{in}}$. The surface integral in~\eqref{eq:plasma-mass-flux} therefore vanishes, implying conservation of the plasma mass, $dm_{\mathrm{pl}}/dt = 0$.

Equations~\eqref{eq:plasma-motion-def} and~\eqref{eq:plasma-continuity-def} can be combined to yield
\begin{equation}
\label{eq:expression-for-f}
    \mathbf{f} 
    = 
    \frac{\partial(\rho\,\mathbf{v})}{\partial t} 
    + 
    \nabla\cdot(\rho\,\mathbf{v}\mathbf{v} 
    +
    \mathbf{P})
\end{equation}
with $\mathbf{v}\mathbf{v}$ denoting the dyadic product of $\mathbf{v}$ with itself. Projecting~\eqref{eq:expression-for-f} onto $\mathbf{e}_X$ and performing integration over the same $\Omega_{\mathrm{in}}$ as in~\eqref{eq:plasma-mass-def} allows us to obtain
\begin{equation}
\label{eq:sideways-force-on-the-plasma}
    F_{X}^{\mathrm{pl}} 
    = 
    \frac{d}{dt} \int\limits_{\Omega_{\mathrm{in}}} \rho\, (\mathbf{v}\cdot\mathbf{e}_X)\,\mathrm{d}V 
    +
    \oint\limits_{S_{1}^{\mathrm{in}}}\mathbf{e}_X\cdot(\rho\,\mathbf{v}\mathbf{v}\ + \mathbf{P})\cdot\mathrm{d}\mathbf{S}_{1}^{\mathrm{in}},
\end{equation}
where
\begin{equation}
\label{eq:sideways-force-on-the-plasma-def}
    F_{X}^{\mathrm{pl}}\equiv\int\limits_{\Omega_{\mathrm{in}}}\mathbf{f}\cdot\mathbf{e}_X\,\mathrm{d}V
    =
    \frac{1}{\mu_0}\oint\limits_{S_{1}^{\mathrm{in}}}\left\{(\mathbf{B}\cdot\mathbf{e}_X)\,\mathbf{B} - \frac{\mathbf{B}^2}{2}\,\mathbf{e}_X\right\}\cdot\mathrm{d}\mathbf{S}_{1}^{\mathrm{in}}.
\end{equation}
The volume integral in~\eqref{eq:sideways-force-on-the-plasma-def} is converted into a surface integral using a procedure analogous to that employed in deriving~\eqref{F_X-i-w=F_out-F_in} from~\eqref{eq:F-def}. Similar to~\eqref{eq:plasma-mass-flux}, the expressions~\eqref{eq:sideways-force-on-the-plasma} and~\eqref{eq:sideways-force-on-the-plasma-def} can be applied to a disruption scenario with plasma-wall contact. In the presence of a vacuum gap between the plasma and the wall, both the plasma mass density $\rho$ and the plasma pressure tensor $\mathbf{P}$ vanish on $S_{1}^{\mathrm{in}}$. The remaining volume integral admits the following upper bound:
\begin{equation}
\label{eq:plasma-force-upper-bound}
    \left|\frac{d}{dt}\int\limits_{\Omega_{\mathrm{in}}}\rho\,(\mathbf{v}\cdot\mathbf{e}_X)\,\mathrm{d}V \right| \le \gamma^2 m_{\mathrm{pl}} \xi_{\mathrm{max}},
\end{equation}
where $\mathbf{v}=\gamma\boldsymbol{\xi}$ with the displacement $\boldsymbol{\xi}\propto\mathrm{exp}(\gamma t)$ from the plasma equilibrium position. The maximum value of $\boldsymbol{\xi}$ is determined by
\begin{equation}
\label{eq:ksi-max-def}
    \xi_{\mathrm{max}} \equiv \max_{\Omega_{\mathrm{pl}}} |\boldsymbol{\xi}|
\end{equation}
over the plasma volume $\Omega_{\mathrm{pl}}$. 

Combining~\eqref{eq:sideways-force-on-the-plasma} and~\eqref{eq:sideways-force-on-the-plasma-def} with the estimate~\eqref{eq:plasma-force-upper-bound}, we obtain
\begin{equation}
\label{eq:plasma-force-estimate}
    |F_{X}^{\mathrm{pl}}| = 
    \left|\frac{1}{\mu_0}\oint\limits_{S_{1}^{\mathrm{in}}} \left\{(\mathbf{B}\cdot\mathbf{e}_X)\,\mathbf{B} - \frac{\mathbf{B}^2}{2}\,\mathbf{e}_X\right\}\cdot\mathrm{d}\mathbf{S}_{1}^{\mathrm{in}} \right|
    \le \gamma^2 m_{\mathrm{pl}} \xi_{\mathrm{max}}.
\end{equation}
To estimate the right-hand side of this inequality, we consider the idealized configuration of RFX-mod described in Sec.~4.1 of~\cite{Abate2026DoubleWall}. For this purpose, the graphite tiles covering the inner surface of the vacuum vessel are disregarded. Since the plasma-wall gap is $r_1-r_{pl}=0.017\,\mathrm{m}$ for $r_1=0.475\,\mathrm{m}$ and $r_{pl}=0.458\,\mathrm{m}$ given in~\cite{Abate2026DoubleWall}, we take $\xi_{\mathrm{max}}=0.01\,\mathrm{m}$, which is consistent with the assumption of no plasma-wall contact. For $R_0=2\,\mathrm{m}$~\cite{Abate2026DoubleWall}, the plasma volume is $|\Omega_{\mathrm{pl}}|=2\pi^2r_{pl}^2R_0=8.28\,\mathrm{m}^{3}$. Assuming a fully ionized hydrogen plasma and neglecting the electron mass, we estimate the plasma mass as $m_{\mathrm{pl}}\simeq |\Omega_{\mathrm{pl}}| m_p\langle n_e\rangle_V \simeq 1.11\times10^{-6}\,\mathrm{kg}$, where $m_p=1.6726\times10^{-27}\,\mathrm{kg}$ is the proton mass. For the volume-averaged electron density, we adopt $\langle n_e\rangle_V = 8\times10^{19}\,\mathrm{m}^{-3}$ corresponding to the upper end of the range reported for ultra-low-$q$ plasmas in RFX-mod~\cite{Zuin2022}. Taking $\gamma=200\,\mathrm{s}^{-1}$~\cite{Abate2026DoubleWall, Zuin2022}, we finally obtain from~\eqref{eq:plasma-force-estimate}
\begin{equation}
    |F_{X}^{\mathrm{pl}}|\lesssim4.44\times10^{-4}\,\mathrm{N}.
\end{equation}
Of particular interest are regimes characterized by substantial wall forces. This upper bound therefore suggests that the sideways force on the plasma is negligibly small compared with that on the wall when $|F_{X, 1}^{w}|\gg\gamma^2m_{\mathrm{pl}}\xi_{\mathrm{max}}$. 

From~\eqref{eq:sideways-force-on-the-plasma-def} and~\eqref{eq:F_X_i_alpha-def}, with $\{\alpha,i\}=\{\mathrm{in},1\}$, it follows that the condition of vanishing sideways force on the plasma is equivalent to
\begin{equation}
\label{eq:F_X_pl=0}
    F_{X,1}^{\mathrm{in}} = 0.
\end{equation}
Imposing this requirement on~\eqref{eq:F_X_i-alpha} with $\alpha=\mathrm{in}$ and using
\begin{equation}
    \varphi_{1, \pm1}^{\mathrm{in}}
    =
    -r_1 
    \left[
        1 + \Gamma_1
    \right] 
    b_{r}^{1, \pm 1}(r_1),
\end{equation}
which is the consequence of~\eqref{eq:phi-internal} at $r=r_1$ for $n=\pm 1$, from~\eqref{eq:F_X_pl=0} we obtain
\begin{equation}
\label{eq:(1,1)-(1,-1)}
    b_{r}^{1,1} - b_{r}^{1,-1} 
    = 
    \frac{2\Gamma_1}{q_1 + (q_1 + 1)\Gamma_1}
    b_{r}^{1,1}
\end{equation}
for the amplitudes $b_{r}^{1,\pm1}$ at $S_{1}^{\mathrm{in}}$. For the common growth rate $\gamma\equiv\gamma_{1}=\gamma_{-1}$, we have introduced $\Gamma_i\equiv\Gamma_{i,1}=\Gamma_{i,-1}$ and $D_i\equiv D_{i}(\gamma)$.

Equation~\eqref{eq:(1,1)-(1,-1)} is a multi-wall equivalent of~$(27)$ in~\cite{Mironov2017}. In the particular case $N=1$, for which $\Gamma_1=\gamma\tau_1$ by~\eqref{eq:Gamma-recurrence}--\eqref{eq:gamma-terminal-conditions}, we recover the exact form of~$(27)$ in~\cite{Mironov2017} upon identifying $\tau_1$ with $\tau_w$ in the notation of the reference~\cite{Mironov2017}.

Of particular interest is the case $0<q_1<1$, for which the condition of vanishing sideways force on the plasma can formally be satisfied even in the absence of the $(1,-1)$ harmonic. As follows from~\eqref{eq:(1,1)-(1,-1)}, this occurs at $\Gamma_1=q_1/(1-q_1)$, generalizing the single-wall condition discussed immediately after~$(27)$ in~\cite{Mironov2017} and explicitly given by~$(78)$ in~\cite{Pustovitov-2022}. Therefore, the assertion made in Sec.~2 of~\cite{Abate2026DoubleWall} that the $(1,-1)$ harmonic must accompany the development of the $(1,1)$ mode admits an exception that follows from~$(14)$ of that work.

As in~\cite{Mironov2017}, the present model requires $\gamma_{1}=\gamma_{-1}=\gamma$, where $\gamma_{1}$ and $\gamma_{-1}$ are the growth rates of the $(m,n)=(1,1)$ and $(m,n)=(1,-1)$ kink modes, respectively. The equality of $\gamma_{1}$ and $\gamma_{-1}$ is a consequence of the assumed exponential time dependence of the perturbations combined with the condition~\eqref{eq:F_X_pl=0} of vanishing sideways force on the plasma. Relaxing this restriction would allow for a more general description in which different modes may evolve with distinct growth rates. Such an extension of the model would facilitate a more direct comparison with the RFX-mod experiments~\cite{Abate2025}, in which the two kink modes were observed to coexist with $\gamma_{1}\ne\gamma_{-1}$ in the presence of a nonzero sideways force on the wall. Here, however, we follow the approach of~\cite{Mironov2017} and use the mode-coupling relation~\eqref{eq:(1,1)-(1,-1)} to evaluate $F_{X,i}^{w}$.


\section{Sideways force on the resistive wall}
\label{sec:sideways-wallf-rce}

The final step in determining the $\gamma$-dependence of $F_{X, i}^{w}$ in~\eqref{eq:sideways-force-on-i-th-wall-through-C} is to express $C_{i,1} + C_{i,-1}$ in terms of $b_{r}^{1,1}(r_{pl})$. Combining~\eqref{eq:C-def} with~\eqref{eq:br-ri-br-rpl}, we obtain
\begin{equation}
\label{eq:sum-of-C-parameters}
    C_{i,1} + C_{i,-1} =
    \cfrac{\gamma\tau_i}{\prod\limits_{l=1}^{i} D_{l}(\gamma)}\left[(1+q_i)\,\dfrac{b_{r}^{1,-1}}{b_{r}^{1,1}} + 1 - q_i\right]\, b_{r}^{1,1}.
\end{equation}
Here we have used $\gamma_{1}=\gamma_{-1}\equiv\gamma$, so that $\Gamma_{1,1}=\Gamma_{1,-1}\equiv\Gamma_{1}$. Both amplitudes in~\eqref{eq:sum-of-C-parameters} are taken at $r=r_{pl}$. Since~\eqref{eq:b_r_(i,n)} gives the same factor $D_1$ for both harmonics, it follows from~\eqref{eq:(1,1)-(1,-1)} that 
\begin{equation}
\label{eq:plasma-amplitudes-ratio}
    \dfrac{b_{r}^{1,-1}}{b_{r}^{1,1}} 
    =
    \cfrac{
    q_1 + (q_1 - 1)\, \Gamma_1
    }{
    q_1 + (q_1 + 1)\, \Gamma_1
    }.
\end{equation}
Substituting~\eqref{eq:plasma-amplitudes-ratio} into~\eqref{eq:sum-of-C-parameters} gives

\begin{equation}
\label{eq:sum-of-Cs}
    C_{i,1} + C_{i,-1} = 2\, f_i(\gamma)\, b_{r}^{1,1}(r_{pl})
\end{equation}
with
\begin{equation}
\label{eq:Hi-def}
    f_{i}(\gamma)
    \equiv
    \frac{\gamma\tau_i}
         {\displaystyle\prod_{l=1}^i D_{l}(\gamma)}
    \,
    \cfrac{q_1 + (q_1 - q_i)\,\Gamma_1}{q_1 + (q_1 + \ 1)\,\Gamma_1}.
\end{equation}
By~\eqref{eq:sideways-force-on-i-th-wall-through-C}, the sideways force acting on the $i$-th wall is therefore
\begin{equation}
\label{eq:sideways-wall-force-general-case}
    F_{X, i}^{w} 
    =
    2\pi^2 \mu_0^{-1} R_0 r_{pl}B_J b_{r}^{1,1}(r_{pl}) f_i(\gamma), 
\end{equation}
where $B_J\equiv B_{0\theta}(r_{pl})$ and $r_{pl}B_J=r_{i}B_{0\theta}(r_i)$ as stated immediately after~\eqref{eq:B-0-def}.

The entire dependence of~\eqref{eq:sideways-wall-force-general-case} on $\gamma$ is contained in $f_{i}(\gamma)$ defined by~\eqref{eq:Hi-def}. Its three factors have distinct physical interpretations. The factor $\gamma\tau_i$ represents the local resistive response of the $i$-th wall. The reciprocal of the product $\prod_{l=1}^{i}D_{l}(\gamma)$ accounts for the propagation of the magnetic perturbation from the plasma surface through the nested regions to the $i$-th wall. The remaining factor contains the effect of the coupling between the $(m,n)=(1,1)$ and $(m,n)=(1,-1)$ harmonics resulting from the condition of vanishing sideways force on the plasma.

Let us first consider the innermost wall. With $\kappa_1=r_{pl}/r_1$ and $q_1=q_{pl}/\kappa_1^2$,~\eqref{eq:Hi-def} with~\eqref{eq:Dk} gives
\begin{equation}
\label{eq:f-1-def}
    f_1(\gamma) 
    = 
    \dfrac{\kappa_1^2\gamma\tau_1}{(1 + \beta_1\Gamma_1)[1 + (1+1/q_1)\Gamma_1]}.
\end{equation}
For $N=1$, $\Gamma_1=\gamma\tau_1$ and therefore $F_{X,1}^{w}$ with~\eqref{eq:f-1-def} recovers~$(33)$--$(34)$ of the original single-wall model~\cite{Mironov2017} upon identifying $\tau_1$ with $\tau_w$ in their notation. Note that the factor $\mu_0^{-1}$ is absent from their equation because the conversion to SI units is performed at a later stage of their work.

\begin{figure}[t]
    \centering

    \includegraphics[
        width=1\linewidth
    ]{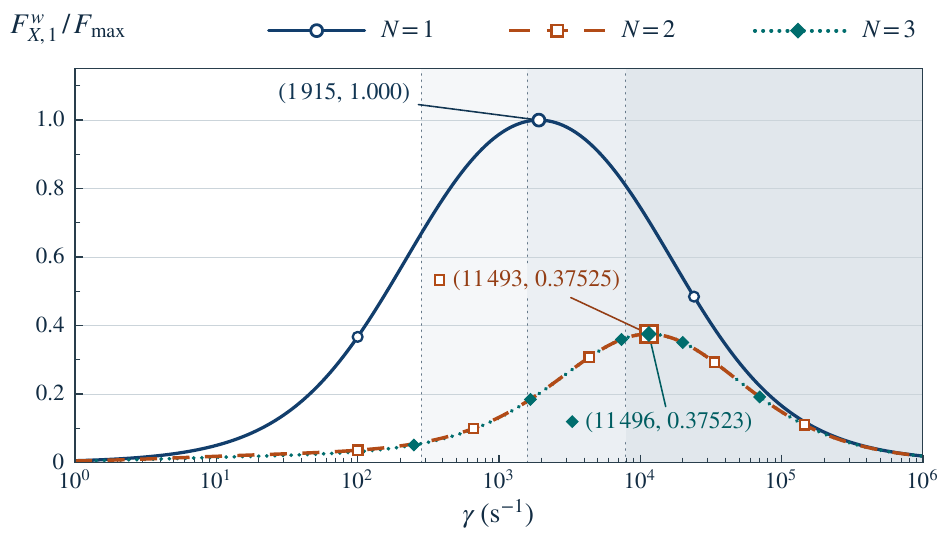}

    \caption{Sideways force on the Vacuum Vessel (VV) wall for the RFX-mod device~\cite{Abate2025} with $r_{pl}=459\,\mathrm{mm}$ and $q_{pl}=0.9$. Here $F_{\mathrm{max}}$ is given by~\eqref{eq:force-max-def}. The solid blue curve corresponds to a configuration with VV alone $(N=1)$. The dashed orange dependence represents the system with $N=2$, namely VV and the Passive Stabilizing Shell. The remaining green curve extends the two-wall case to three-walls by including the Toroidal Support Structure. The dotted vertical lines mark the values~\eqref{eq:thin-wall-criterion} of $\Xi_{N}=1$ at $\gamma=\{7877,\,1592,\,283 \}\,\mathrm{s}^{-1}$ for $N=\{1,2,3\}$, respectively.} 
    \label{fig:first-wall-rfx-MP2017}
\end{figure}

\begin{figure}[t]
    \centering
    
    \includegraphics[
    width=1\linewidth
    ]{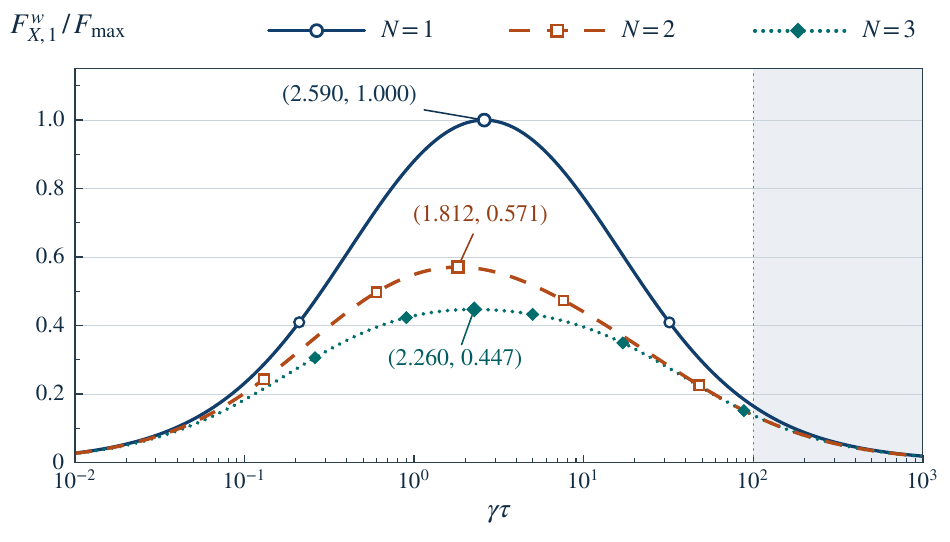}

    \caption{Sideways force on the innermost wall in units of $F_{\mathrm{max}}$ given by~\eqref{eq:force-max-def} for $q_{pl}=0.9$, $\tau_i=\tau$ and $\kappa_i=0.92$ for all $i$, including $\kappa_1=r_{pl}/r_1$. For $d_i/r_i=0.01$ the shaded region $\gamma\tau\ge100$ lies outside the thin-wall approximation for all three curves.} 
    \label{fig:first-wall-equal-MP2017}
\end{figure}

Following~$(35)$ and~$(37)$ of~\cite{Mironov2017}, by $\gamma_m$ we denote the growth rate,
\begin{equation}
\label{eq:gamma-maximum-def}
    \gamma_m\tau_1
    \equiv
    \left[\beta_1(1 + \kappa_1^2 / q_{pl})\right]^{-1/2}
    \qquad
    \text{with}
    \qquad
    \beta_1=0.5(1-\kappa_1^2),
\end{equation}
at which the single-wall force attains its maximum
\begin{equation}
\label{eq:force-max-def}
    F_{\mathrm{max}}
    \equiv
    F_{X,1}^{w}(\gamma_m)
    =
    2\pi^2\mu_{0}^{-1}R_0r_{pl}B_J b_{r}^{1,1}(r_{pl})g_1,
\end{equation}
where
\begin{equation}
\label{eq:g-def}
    g_1\equiv\cfrac{\kappa_1^2}{\left(\sqrt{\beta_1} + \sqrt{1 + \kappa_1^2 / q_{pl}}\right)^{2}}.
\end{equation}
As follows from~\eqref{eq:Gamma-recurrence}, adding an additional outer wall increases $\Gamma_{1}$. This, in its turn, reduces the force on the first wall at fixed $b_{r}^{1,1}(r_{pl})$ for every $\gamma > 0$ and $q_{pl} > 0$. This effect is demonstrated in Figs.~\ref{fig:first-wall-rfx-MP2017} and~\ref{fig:first-wall-equal-MP2017}. In Fig.~\ref{fig:first-wall-rfx-MP2017}, the sideways force on the first wall in units of $F_{\mathrm{max}}$ is plotted for the RFX-mod configurations~\cite{Abate2025} with Vacuum Vessel (VV) alone, Passive Stabilizing Shell (PSS) added $(N=2)$, and Toroidal Support Structure (TSS) included as last $(N=3)$. 

For Fig.~\ref{fig:first-wall-rfx-MP2017}, we use the RFX-mod parameters reported in Sec.~3 and Table~2 of~\cite{Abate2025} that are complemented by $q_{pl}=0.9$ representing a plasma in ultra-low-q regimes~\cite{Abate2026DoubleWall}. For this configuration, $r_{pl}=459\,\mathrm{mm}$ and each mentioned triplet corresponds to the values of VV $(i=1)$, PSS $(i=2)$, and TSS $(i=3)$, respectively: $r_i=\{475,\,511.5,\,555\}\,\mathrm{mm}$, $d_i=\{30,\,3,\,45\}\,\mathrm{mm}$, $\tau_i=\{2.01,\,107.13,\,43.59\}\,\mathrm{ms}$, and $\kappa_i=\{0.96632,\,0.92864,\,0.92162\}$. 

With them, we see that the wall-force maxima occur at $\gamma=\{1915,\,11493,\,11496\}\,\mathrm{s}^{-1}$. However, the thin-wall approximation requires
\begin{equation}
\label{eq:thin-wall-criterion}
    d_i/r_i\ll 1,
    \qquad
    \Xi_N\equiv\max\limits_{1\le i\le N}(\gamma\tau_id_i/r_i)\ll 1.
\end{equation}
In Fig.~\ref{fig:first-wall-rfx-MP2017}, the dotted vertical lines correspond to $\Xi_N=1$ for $N=\{1,2,3\}$ at the growth rates $\gamma=\{7877,\,1592,\, 283\}\,\mathrm{s}^{-1}$. The last two maxima lie outside the thin-wall approximation and are both about $0.375 F_{\mathrm{max}}$. Although the two curves representing $N=2$ and $N=3$ almost coincide on the plotted scale, at $\gamma=20\,\mathrm{s}^{-1}$ $(\Xi_2=0.0126,\,\, \Xi_3=0.071)$ the third wall reduces the force on the VV by $18\%$.

Let us now take equal resistive wall times $\tau_i=\tau$ and a common radius ratio $\kappa_i=\kappa=0.92$, close to $r_1/r_2=0.929$ and $r_2/r_3=0.922$ in the RFX-mod device~\cite{Abate2025}. With these parameters, the sideways force on the innermost wall in units of $F_{\mathrm{max}}$ is shown in Fig.~\ref{fig:first-wall-equal-MP2017}. As we can see, the maximum shifts from $\gamma\tau=2.59$ to $1.812$ on adding the second wall $(N=2)$ and back to $2.26$ on placing the third one $(N=3)$. In contrast to this non-monotonic dependence, the magnitude of the wall-force maximum decreases with each additional outer wall. The peak force decreases successively from $F_{\mathrm{max}}$ to $0.571F_{\mathrm{max}}$ and $0.447F_{\mathrm{max}}$ for $N=2$ and $N=3$, respectively. With $d_i/r_i=0.01$ for any $i$, all three maxima occur at $\max\{\Xi_{1},\,\Xi_{2},\,\Xi_{3}\}< 0.03$, well within the range of validity of the thin-wall approximation~\eqref{eq:thin-wall-criterion}.

Now, we discuss some properties of~\eqref{eq:sideways-wall-force-general-case}. For $\gamma>0$, the relative signs of the wall forces follow directly from~\eqref{eq:sideways-wall-force-general-case}. Normalizing $F_{X,i}^{w}$ by $F_{X,1}^{w}$ and using $q_i\propto r_i^2$, we obtain
\begin{equation}
\label{eq:ratio-ith-force-to-first-wall}
    \dfrac{F_{X,i}^{w}}{F_{X,1}^{w}}
    =
    \dfrac{\tau_i}{\tau_1}
    \times
    \dfrac{1 - (r_i^2/r_1^2-1)\,\Gamma_1}{\prod\limits_{l=2}^{i} D_{l}}.
\end{equation}
Here $\Gamma_{1}$ is given by~\eqref{eq:Gamma-recurrence} with $i=1$ and $D_{l}$ is defined by~\eqref{eq:Dk}. The relation~\eqref{eq:ratio-ith-force-to-first-wall} reveals how the wall geometries and their electromagnetic responses govern the redistribution of forces among the walls within the present quasi-cylindrical model. 

In the coincident-wall limit $r_i\to r_1$, we have $D_i \to 1$ for $i\ge2$ and $\Gamma_1\to\gamma\tau_{\mathrm{eff}}$ with $\tau_{\mathrm{eff}}$ introduced in~\eqref{eq:tau-eff-def}. The effective single-wall force representation $F_{X,\mathrm{eff}}^{w}$ with the effective wall time~\eqref{eq:tau-eff-def} is then given by
\begin{equation}
\label{eq:effective-single-wall}
    F_{X,\mathrm{eff}}^{w}
    \equiv 
    4\pi^2\mu_{0}^{-1}R_0r_{pl}\kappa^2f_{\mathrm{eff}}(\gamma)B_J b_{r}^{1,1}(r_{pl}),
\end{equation}
where
\begin{equation}
\label{eq:f-eff-def}
    f_{\mathrm{eff}}(\gamma)
    \equiv
    \dfrac{1}{1 + (1 + \kappa^2/q_{pl})\gamma\tau_{\mathrm{eff}}}\times
    \dfrac{\gamma\tau_{\mathrm{eff}}}{2 + \gamma\tau_{\mathrm{eff}}(1 - \kappa^2)}
\end{equation}
with $\kappa\equiv\kappa_{1}$. Expressions~\eqref{eq:effective-single-wall}--\eqref{eq:f-eff-def} are essentially~$(33)$--$(34)$ in~\cite{Mironov2017} upon identifying $\tau_w$ with $\tau_{\mathrm{eff}}$. Note that the factor $\mu_{0}^{-1}$ is absent from their equation~$(33)$ because the conversion to SI units is performed at a later stage in~\cite{Mironov2017}.

\begin{figure}[t]
    \centering

    \includegraphics[
        width=0.98\linewidth
    ]{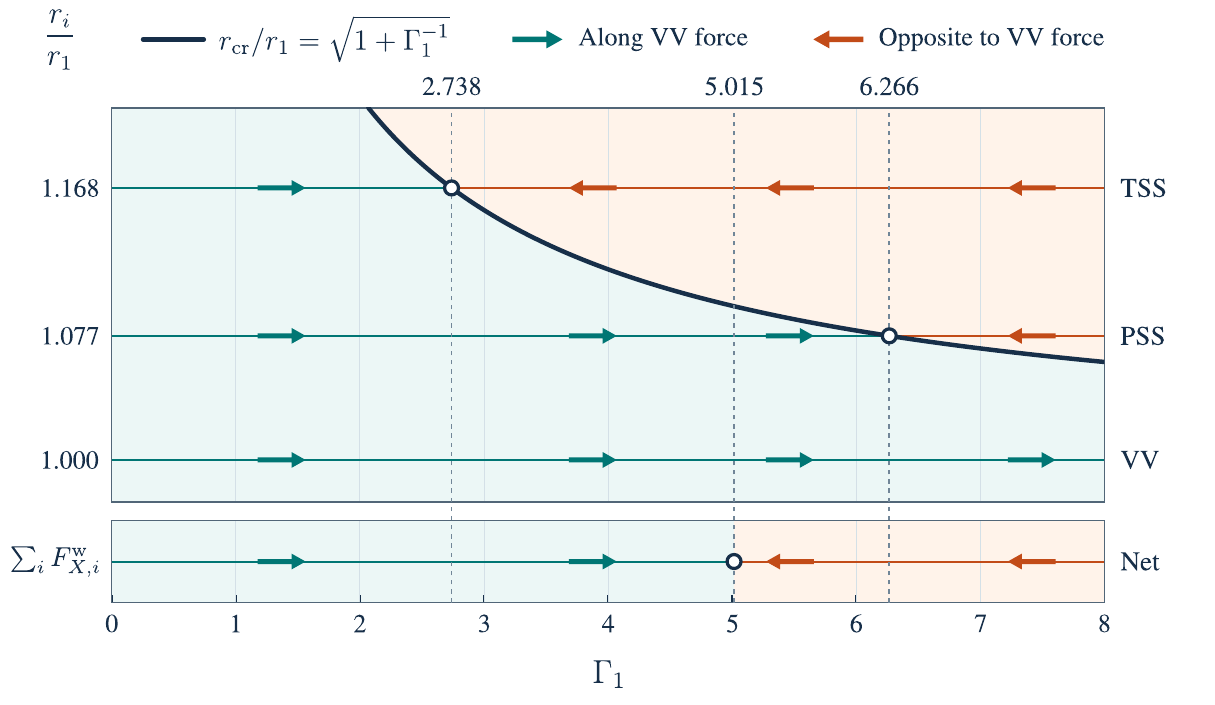}

    \caption{Directions of the sideways forces acting on the three resistive structures of the RFX-mod device for the wall parameters given in Table~2 of~\cite{Abate2025}. The solid dark blue curve shows the normalized critical radius $r_{\mathrm{cr}}/r_1$ as a function of $\Gamma_1$. The arrows pointing to the right and to the left indicate forces directed along and opposite to the force on the Vacuum Vessel (VV), respectively. Their lengths are unrelated to the force magnitudes. The open circles in the upper panel mark the reversal of the forces on the Toroidal Support Structure (TSS) and the Passive Stabilizing Shell (PSS) at $\Gamma_1\simeq2.738$ and $6.266$, respectively. The lower panel shows the direction of the net sideways force $\sum_{i=1}^{3}F_{X,i}^{w}$, which vanishes at $\Gamma_1\simeq5.015$.} 
    \label{fig:RFXmod_critical_radius}
\end{figure}

The criterion for a reversal of the force direction relative to that on the innermost wall naturally arises from~\eqref{eq:ratio-ith-force-to-first-wall}. Indeed, $F_{X,i}^{w}\,F_{X,1}^{w}<0$ is equivalent to
\begin{equation}
\label{eq:reversal-criterion}
    \dfrac{r_i}{r_{\mathrm{cr}}} > 1,
\end{equation}
where the critical radius is defined by
\begin{equation}
\label{eq:critical-radius-def}
    r_{\mathrm{cr}}
    \equiv
    r_1\left(1 + \dfrac{1}{\Gamma_{1}}\right)^{1/2}.
\end{equation}
Since $\Gamma_{1}$ increases with each new wall added, $r_{\mathrm{cr}}$ decreases with $N$. If the reversal occurs, it starts with the outermost wall, followed by successive walls in order of decreasing radius. This shows that $r_{\mathrm{cr}}$ separates the wall system into two groups experiencing oppositely directed sideways wall forces, with at most one change of sign across the entire sequence of the walls. This effect is illustrated in Fig.~\ref{fig:RFXmod_critical_radius} for three resistive structures of the RFX-mod device~\cite{Abate2025}. However, it remains an open question whether the predicted force reversal survives the inclusion of toroidal corrections or is merely an artifact of the quasi-cylindrical approximation.  

\begin{figure}[!t]
    \centering

    \includegraphics[
        width=1\linewidth
    ]{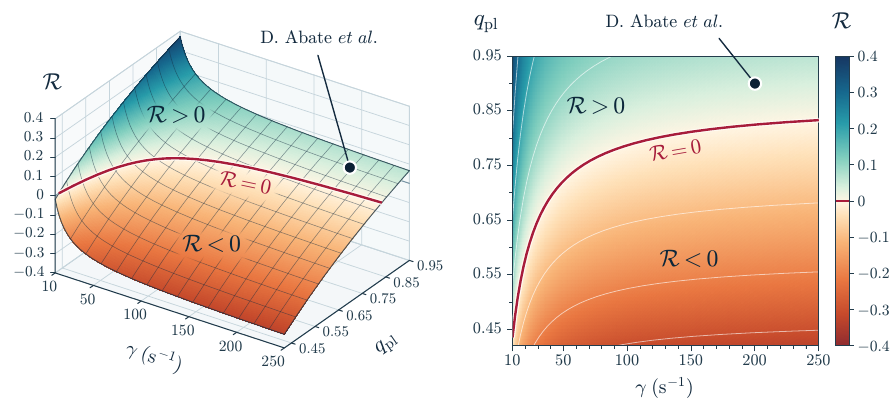}

    \caption{Both panels show the dependence~\eqref{eq:R-def} of $\mathcal{R}$ on $\{\gamma,\,q_{pl}\}$ for the RFX-mod parameters~\cite{Abate2026DoubleWall}: $r_{pl}=0.458\,\mathrm{m}$, $r_{1}=0.475\,\mathrm{m}$, $r_2=0.5115\,\mathrm{m}$, $\tau_1=2\,\mathrm{ms}$ and $\tau_2=107.1\,\mathrm{ms}$. The point labelled ``D.~Abate \textit{et al}.'' corresponds to the RFX-mod case considered in Sec.~4.1 of~\cite{Abate2026DoubleWall} with $q_{pl}=0.9$ and $\gamma=200\,\mathrm{s}^{-1}$. The solid red curve $\mathcal{R}=0$ divides the area into two regions, where $\mathcal{R}>0$ and $\mathcal{R}<0$.} 
    \label{fig:RFX_qcr}
\end{figure}

The same critical radius $r_{\mathrm{cr}}$ determines the amplitude ratio of the two helical harmonics. Using $q\propto r^2$ outside the plasma, we can rewrite~\eqref{eq:plasma-amplitudes-ratio} as
\begin{equation}
\label{eq:R-def}
    \mathcal{R}
    \equiv
    \dfrac{b_{r}^{1,-1}(r_{pl})}{b_{r}^{1,1}(r_{pl})}
    =
    \dfrac{q(r_{\mathrm{cr}}) - 1}{q(r_{\mathrm{cr}}) + 1}.
\end{equation}
With a given $b_{r}^{1,1}(r_{pl})\ne 0$, the $(1,-1)$ harmonic vanishes at $q(r_{\mathrm{cr}})=1$. The two amplitudes have the same sign for $q(r_{\mathrm{cr}})>1$ and the opposite signs for $q(r_{\mathrm{cr}})<1$. The dependence~\eqref{eq:R-def} of $\mathcal{R}$ on $\{\gamma,\,q_{pl}\}$ is shown in Fig.~\ref{fig:RFX_qcr} for the RFX-mod parameters~\cite{Abate2026DoubleWall}: $r_{pl}=0.458\,\mathrm{m}$, $r_{1}=0.475\,\mathrm{m}$, $r_2=0.5115\,\mathrm{m}$, $\tau_1=2\,\mathrm{ms}$ and $\tau_2=107.1\,\mathrm{ms}$. Substituting these numbers, $q_{pl}=0.9$ and $\gamma=200\,\mathrm{s}^{-1}$ into~\eqref{eq:Gamma-recurrence}--\eqref{eq:gamma-terminal-conditions} and~\eqref{eq:R-def} for $N=2$ gives $\Gamma_1=7.8666$, $q(r_{\mathrm{cr}})=1.0911$ and $\mathcal{R}=0.04357$. This indicates that the amplitude of the $(m,n)=(1,-1)$ harmonic is about $4.36\%$ of that of the $(1,1)$ mode, with both amplitudes having the same sign.

As follows from~\eqref{eq:ratio-ith-force-to-first-wall}--\eqref{eq:R-def}, the critical radius $r_{\mathrm{cr}}$ governs both the direction of the sideways force on the $i$-th wall and the relative amplitudes of the two coupled harmonics. The force vanishes at $r_{\mathrm{cr}}=r_i$ and reverses direction as $r_{\mathrm{cr}}$ crosses $r_i$. Furthermore, for $b_{r}^{1,1}\ne0$, the ratio $b_r^{1,-1}/b_r^{1,1}$ changes sign as $q(r_{\mathrm{cr}})$ passes through unity, with the $(1,-1)$ harmonic vanishing at $q(r_{\mathrm{cr}})=1$. Some of these features may, however, be artifacts of the quasi-cylindrical approximation. A more refined analytical treatment incorporating toroidal corrections may be required to clarify this issue.

While the effect of toroidal corrections remains to be established, the internal consistency of the quasi-cylindrical approximation can already be examined within the framework of the present model. This issue is particularly relevant in view of the predicted reversal of the sideways forces acting on the outer walls. As shown above, the oppositely directed forces partially compensate one another and may even cancel completely at a certain value of $\gamma$. It is therefore important to examine whether the resulting expressions for the individual wall forces are consistent with the general force balance. 

Since $\mathbf{j}=\mathbf{0}$ in each of the vacuum regions separating the adjacent walls, the exact Maxwell-stress formulation requires
\begin{equation}
\label{eq:vacuum-force-balance}
    F_{X,i-1}^{\mathrm{out}}
    =
    F_{X,i}^{\mathrm{in}},
    \qquad i=2,\ldots,N.
\end{equation}
Consequently, summing the forces acting on the individual walls gives
\begin{equation}
\label{eq:total-force-balance}
    \sum_{i=1}^{N} F_{X,i}^{w}
    =
    F_{X, N}^{\mathrm{out}} - F_{X, 1}^{\mathrm{in}}.
\end{equation}
With $F_{X,1}^{\mathrm{in}}=0$, the net sideways force acting on the entire wall system can be calculated in two different ways, either by summing the forces acting on the individual walls or by evaluating the Maxwell-stress integral over the outer surface of the outermost wall.

The equivalence of these two procedures, however, is not generally preserved within the quasi-cylindrical approximation. To quantify the departure from~\eqref{eq:total-force-balance}, we introduce the normalized residual
\begin{equation}
\label{eq:model-error}
    \delta_N\equiv
    1-\dfrac{\sum_{i=1}^{N} F_{X,i}^{w}}{F_{X,N}^{\mathrm{out}}}
    =
    -1 + \prod\limits_{j=2}^{N}(1 + \beta_j\Gamma_j),
\end{equation}
where $F_{X,N}^{\mathrm{out}}\ne0$ and $\beta_j$ is introduced in~\eqref{eq:beta-def}. The quantity $\delta_N$ characterizes the internal consistency of the adopted approximation with respect to the force balance across the vacuum regions separating adjacent walls. In the particular case of a single resistive wall, $\delta_1=0$. For $N\geq2$, $\delta_N$ is a strictly increasing function of $\gamma$ for any given set of strictly nested resistive walls. Interestingly, the residual is independent of the resistive wall time $\tau_1$ of the innermost wall, the plasma minor radius $r_{pl}$, and the edge safety factor $q_{pl}$.

We now examine whether the same property holds for the analytical double-wall model of D.~Abate et al.~\cite{Abate2026DoubleWall}. While their~$(15)$ agrees with our result for the force acting on the first wall upon restoring the factor $\mu_{0}^{-1}$ in SI units, their expression for the force acting on the second wall (the last unnumbered equation in Sec.~5.1 of~\cite{Abate2026DoubleWall}) is inconsistent with the matching conditions. The first and second walls are not interchangeable. For $m=1$, the contribution of $\text{wall}_1$ to $b_r$ in the vacuum gap varies as $r^{-2}$, whereas that of $\text{wall}_2$ is constant (see~$(14)$ and~$(19)$ of~\cite{Pustovitov-2001}). With no external perturbation sources, $b_r\propto r^{-2}$ outside $\text{wall}_2$, and~\eqref{eq:Gamma-recurrence}--\eqref{eq:gamma-terminal-conditions} give $\Gamma_2=\gamma\tau_2$. Thus the $\tau_1$-dependent $\Gamma_{1,1}^{(2)}$ of~\cite{Abate2026DoubleWall} cannot serve as $\Gamma_{2}$. According to~\eqref{eq:b_r_(i,n)}, both harmonics are attenuated by the same factor $D_{2}^{-1}$. With these local amplitudes, equation~$(13)$ of~\cite{Abate2026DoubleWall} yields~\eqref{eq:ratio-ith-force-to-first-wall} for $i=2$.

For the RFX-mod and RFX-mod2 examples in Secs.~4-5 of~\cite{Abate2026DoubleWall} at $\gamma=200\,\mathrm{s}^{-1}$,~\eqref{eq:reversal-criterion} predicts oppositely directed wall forces in both cases. On the contrary, both forces of~\cite{Abate2026DoubleWall} have the same sign. Substituting these forces into the definition of $\delta_2$ in~\eqref{eq:model-error}, while retaining the normalization by $F_{X,2}^{\mathrm{out}}$, gives $-1.83$ and $-1.31$, respectively. Both calculations of~\cite{Abate2026DoubleWall}, if taken as is, give negative values of $\delta_2$ and show a substantial force imbalance.   

The assumed plasma-$\text{wall}_1$ vacuum gap provides an independent check. For an ideal plasma, the displacement $\boldsymbol{\xi}$ and the magnetic perturbation $\mathbf{b}$ are related by~\cite{Bernstein1958, Kadomtsev1966, Freidberg1987, Miyamoto1997} 
\begin{equation}
\label{eq:ksi-and-b-connection}
    \mathbf{b}=\nabla\times(\boldsymbol{\xi}\times\mathbf{B}_0),    
\end{equation}
which gives for the radial components
\begin{equation}
    b_r = \mathbf{B}_0\cdot\nabla\xi_r
\end{equation}
in the quasi-cylindrical model. This relation applies separately to each helical harmonic. Combining~\eqref{eq:b_r_(i,n)} with~$(48)$ of~\cite{Mironov2017} gives
\begin{equation}
\label{eq:displacement}
    |\xi_{r}^{1,1}(r_{pl})|
    =
    r_{pl}\,
    \left|\dfrac{D_1}{1-q_{pl}}\,
    \dfrac{B_{1,1}}{B_J}\right|.
\end{equation}
For both configurations considered in~\cite{Abate2026DoubleWall}, we take $R_0=2\,\mathrm{m}$, $B_{0\zeta}=0.4\,\mathrm{T}$, $q_{pl}=0.9$, $\gamma=200\,\mathrm{s}^{-1}$, and $B_{1,1}=b_{r}^{1,1}(r_1)=1.2\,\mathrm{mT}$. For RFX-mod, we use $r_{pl}=458\,\mathrm{mm}$, $r_1=475\,\mathrm{mm}$, $r_2=511.5\,\mathrm{mm}$, $\tau_1=2\,\mathrm{ms}$, and $\tau_2=107.1\,\mathrm{ms}$. The corresponding parameters for RFX-mod2 are $r_{pl}=489\,\mathrm{mm}$, $r_1=511.5\,\mathrm{mm}$, $r_2=555\,\mathrm{mm}$, $\tau_1=107.1\,\mathrm{ms}$, and $\tau_2=43.6\,\mathrm{ms}$. With these parameters,~\eqref{eq:Gamma-recurrence}--\eqref{eq:gamma-terminal-conditions} and~\eqref{eq:Dk} give $D_1=1.373$ and $2.313$, respectively. Using $B_J=r_{pl}B_{0\zeta}/(R_0 q_{pl})$, we obtain from~\eqref{eq:displacement} the radial plasma displacement amplitudes of approximately $74.14\,\mathrm{mm}$ and $124.89\,\mathrm{mm}$, respectively. The assumed perturbation of~\cite{Abate2026DoubleWall} is therefore incompatible with a detached ideal plasma in either configuration.

A sufficiently small perturbation amplitude would, of course, be consistent with the assumption of no plasma-$\text{wall}_1$ contact. However, since both evaluations of the net sideways force depend linearly on the perturbation amplitude, the normalized residual~\eqref{eq:model-error} remains unchanged. Thus, even for displacements much smaller than the plasma-$\text{wall}_1$ gap, the relative discrepancy remains of order unity in both examples.

\section{Conclusion}
\label{sec:conclusion}

The present analysis extends the original quasi-cylindrical single-wall model~\cite{Mironov2017} to an arbitrary number of concentric resistive walls. An expression~\eqref{eq:sideways-wall-force-general-case} for the sideways force acting on each individual wall has been derived. In the coincident-wall limit, the net sideways force reduces to the single-wall result with the effective resistive wall time~\eqref{eq:tau-eff-def}.

At fixed $\gamma>0$ and a given perturbation amplitude at the plasma surface, the addition of an outer wall reduces the magnitude of the force acting on the innermost wall. A critical radius~\eqref{eq:critical-radius-def} has been identified beyond which the forces acting on the outer walls oppose that on the innermost wall. The individual wall forces may therefore partially or even completely cancel one another.

The quasi-cylindrical approximation, however, does not generally preserve force balance across the vacuum regions. The smallness of the inverse aspect ratio alone does not guarantee the smallness of the normalized residual~\eqref{eq:model-error}. Whether the predicted force reversal and cancellation survive the inclusion of toroidal corrections remains an open question. Addressing this issue requires a consistent treatment of the corrections to the equilibrium field, the perturbed magnetic field, and the surface element identified in~\eqref{eq:force-T}.

\nocite{aipTitles}
\bibliographystyle{aipnum4-2}
\bibliography{refs}

\end{document}